\documentclass[11pt]{article}
\usepackage[T1]{fontenc}
\usepackage{lmodern,amsmath,amssymb,amsthm}
\usepackage[margin=1.05in]{geometry}
\usepackage{tikz}
\usetikzlibrary{arrows.meta}
\definecolor{ink}{HTML}{1B2434}
\definecolor{slate}{HTML}{455467}
\definecolor{gridink}{HTML}{ADB4BE}
\definecolor{cellink}{HTML}{8792A0}
\definecolor{coast}{HTML}{1259AD}
\definecolor{marine}{HTML}{123F76}
\definecolor{sky}{HTML}{DAEAFB}
\definecolor{ember}{HTML}{DE4513}
\definecolor{rust}{HTML}{A52E09}
\definecolor{peach}{HTML}{FFE1C4}
\definecolor{gold}{HTML}{E39A03}
\definecolor{mulberry}{HTML}{8D1964}
\definecolor{clay}{HTML}{9D6236}
\definecolor{umber}{HTML}{76491E}
\definecolor{sand}{HTML}{D5AB7C}
\definecolor{ivory}{HTML}{FFFCF6}
\definecolor{honey}{HTML}{FFCA5B}
\definecolor{apricot}{HTML}{FFE0BD}
\tikzset{
 plate/.style={x=1cm,y=1cm,font=\sffamily\fontsize{9.4}{11.3}\selectfont,
   ink,line cap=round,line join=round,>=Stealth},
 tag/.style={anchor=west,inner sep=0pt,font=\sffamily\bfseries\fontsize{9.7}{11.5}\selectfont},
 labeltext/.style={anchor=west,inner sep=0pt},
 mesh/.style={draw=gridink,line width=.38pt},
 seam/.style={draw=ink,dash pattern=on 4.1pt off 2.55pt,line width=1.2pt},
 window/.style={fill=honey!24!white,draw=umber,
   dash pattern=on 2.9pt off 1.9pt,line width=.64pt},
 strand/.style={draw=#1,line width=3.15pt,
   preaction={draw=white,line width=4.15pt}},
 maskpoint/.style={circle,minimum size=5.05pt,inner sep=0pt,outer sep=0pt,
   fill=white,draw=ink,line width=1.02pt,
   preaction={draw=white,line width=1.8pt}},
 chosen/.style={rectangle,minimum size=7.25pt,inner sep=0pt,outer sep=0pt,
   fill=ink,draw=white,line width=.68pt},
 leader/.style={line width=.67pt,draw=umber},
 flow/.style={-{Stealth[length=2.55mm,width=1.95mm]},draw=coast,line width=1.09pt,
   shorten <=1.4pt,shorten >=1.4pt},
 pin/.style={circle,minimum size=6.2mm,inner sep=0pt,fill=sky,
   draw=coast,line width=.89pt,text=marine,font=\fontsize{10.6}{11}\selectfont},
}
\newcommand{\warmboard}[3]{%
  \path[top color=sand!74!ivory,bottom color=clay!85!sand,
    draw=clay!90,line width=.38pt]
    (0,0)--(#1,0)--([xshift=1.85pt,yshift=-#3]#1,0)--([xshift=1.85pt,yshift=-#3]0,0)--cycle;
  \path[fill=clay!83!sand,draw=umber,line width=.38pt]
    (#1,0)--(#1,#2)--([xshift=1.85pt,yshift=-#3]#1,#2)--([xshift=1.85pt,yshift=-#3]#1,0)--cycle;
  \path[top color=ivory,bottom color=apricot!27!ivory,draw=clay,line width=.55pt]
    (0,0)--(#1,0)--(#1,#2)--(0,#2)--cycle;
}

\usepackage[colorlinks=true,linkcolor=blue,citecolor=blue,urlcolor=blue]{hyperref}
\hypersetup{pdftitle={Uniform Exponential Loss of Logical Information in the Two-Dimensional Toric Code under Thermal Noise},
  pdfauthor={Qixiang Zhang and Zibo Miao}}
\newcommand{\E}{\mathbb E}
\newcommand{\F}{\mathbb F}
\DeclareMathOperator{\TV}{TV}
\DeclareMathOperator{\Var}{Var}
\DeclareMathOperator{\Adv}{Adv}
\DeclareMathOperator{\Tr}{Tr}
\newtheorem{theorem}{Theorem}[section]
\newtheorem{lemma}[theorem]{Lemma}
\newtheorem{proposition}[theorem]{Proposition}
\newtheorem{corollary}[theorem]{Corollary}
\theoremstyle{remark}\newtheorem{remark}[theorem]{Remark}
\allowdisplaybreaks[1]
\title{Uniform Exponential Loss of Logical Information\\
in the Two-Dimensional Toric Code under Thermal Noise}
\author{Qixiang Zhang\thanks{\,Email: \href{mailto:mcOglory7@gmail.com}{\texttt{mcOglory7@gmail.com}}}%
  \enspace and\enspace Zibo Miao\thanks{\,Email: \href{mailto:miaozibo@hit.edu.cn}{\texttt{miaozibo@hit.edu.cn}}}\\[0.4em]
  \normalsize School of Intelligence Science and Engineering,\\
  \normalsize Harbin Institute of Technology, Shenzhen, Shenzhen 518055, China}
\date{}
\begin{document}
\begingroup
  \makeatletter\let\@fnsymbol\@alph\makeatother
  \maketitle
\endgroup
\begin{abstract}
We study two logical qubits encoded in the ground space of the two-dimensional toric code. Single-edge $X$ and $Z$ errors evolve independently in the two sectors, with fixed pair creation, hopping and annihilation rates $0<A\le H\le B$ in each sector. We allow arbitrary quantum recovery at readout and no earlier intervention. Uniformly in the side length $L\ge2$, the encoded channel converges exponentially in diamond norm to a time-dependent replacement channel that retains the actual syndrome distribution. At fixed rates, the time required to reach diamond error $\varepsilon$ at every size scales as $\Theta(\log(1/\varepsilon))$ as $\varepsilon\downarrow0$. The supremum over sizes of the time for the optimal entanglement fidelity to fall to $1/16+\varepsilon$ has the same order. We adapt the conditional entropy and loop averaging method of Douglas and Mghirbi. A deterministic shell estimate gives a common observation time for translated boxes in each sector. Loop averaging then suppresses the winding bias exponentially in $L$. A signed spectral estimate controls the remaining sizes. Positive signed return probabilities at the empty syndrome give lower bounds for both criteria.
\end{abstract}

\section{Introduction}
A toric-code decoder can learn the boundary of an error chain without learning its winding. All winding classes can have positive probability while nearly all the mass lies in a single class. How well can a reader infer the winding from the final syndrome and the noise law?

We study a fixed ground-space encoding of the toric code~\cite{Kitaev}. The reader has no trajectory record and cannot intervene before readout. Loss of logical information only requires the channel output to become insensitive to the input. In particular, we do not need to show that the defect distribution is close to thermal equilibrium. We compare the encoded channel with one that retains the syndrome statistics at readout and randomizes the logical label. The diamond norm measures the largest trace-norm discrepancy between their outputs, allowing an input entangled with a reference.

Uniformity of the sixteen logical Pauli labels within each syndrome gives an optimal entanglement fidelity of $1/16$. We ask how long the best choice of size keeps this fidelity above $1/16+\varepsilon$, and how soon the diamond error falls to $\varepsilon$ at every size. Both times grow logarithmically in $1/\varepsilon$. Winding parities at the empty syndrome on the smallest torus suffice for the lower bounds.

\paragraph{Relation to earlier work.}
Alicki, Fannes and Horodecki~\cite{AFH} proved a size-independent relaxation gap for thermal dynamics of the two-dimensional toric code. Stengele et al.~\cite{CSS} established modified logarithmic Sobolev inequalities for classes of CSS codes. Their estimate for the expectation of a logical observable in Corollary~1.7 of the preprint carries a polynomial prefactor in the volume. Such a prefactor matters when optimizing over sizes. In Section~\ref{sec:spectral} we isolate the initial-state cost in our own spectral bound and use a separate spatial estimate where this cost becomes large.

Our closest methodological precedent is the preprint of Douglas and Mghirbi~\cite{DM}. Their planar Theorem~12 bounds the lifetime of one qubit at Bell overlap $1/2+\delta$ for arbitrary writes and readers under a complete onsite scalar Davies--Metropolis bath. We restrict the write to the ground space. Our rate triples may differ between sectors and need not be Metropolis rates. Our dynamics has no simultaneous $X$ and $Z$ jump on a bond. Removing such a term from a generator does not by itself transfer an upper bound on lifetime. We adapt their conditional entropy, deletion of Gibbs factors and simultaneous loop averages to binary edge configurations. The estimates below control the entire encoded channel down to arbitrary accuracy and give matching logarithmic orders for both readout criteria.

\paragraph{Strategy.}
The proof has two size regimes. For large tori we first fix a coarse length $r$ using only the rates. In Section~\ref{sec:entropy} entropy entering a box through a suitable shell is bounded by the cost of refreshing the shell itself. This gives an expected refresh cost of order $r/\log r$ in an inner box at a common deterministic time. Section~\ref{sec:mask} spreads a path over order $r$ possible rows and columns. Its mean squared translation cost is then of order $1/\log r$. In Section~\ref{sec:sync} a test on a coarse edge resamples a complete local history, not just its endpoint. The tests overlap. A success criterion checked for every relevant choice of auxiliary bits makes it possible to combine them without assuming conditional independence. The resulting spatial bound improves as $L$ grows. For the remaining sizes, Section~\ref{sec:spectral} uses a signed spectral gap proportional to $L$. Section~\ref{sec:recovery} converts the two estimates into a statement about an optimal quantum reader.

\section{Setting and results}\label{sec:model}
\subsection{Geometry and noise}
Let the vertices be $(\mathbb Z/L\mathbb Z)^2$, $L\ge2$. One qubit is placed on each of the $2L^2$ bonds indexed by their origin and a positive coordinate direction. Parallel bonds at $L=2$ are distinct. Star checks are products of $X$ and plaquette checks are products of $Z$. Each family has one relation, since the primal and dual graphs are connected. The common $+1$ space is the four-dimensional ground space of the standard toric-code Hamiltonian. Let $V$ be a fixed isometry onto this space. Each admissible joint syndrome $s$ labels a rank-four projector $\Pi_s$. We use bits for check violations.

In units with $\hbar=1$, take the generator
\begin{equation}\label{eq:gen}
 \mathcal L(\rho)=-i[K,\rho]+\sum_{x,i,j}
 \left(J_{xij}\rho J_{xij}^\dagger-\tfrac12\{J_{xij}^\dagger J_{xij},\rho\}\right),
 \qquad K=\sum_s k_s\Pi_s,\quad k_s\in\mathbb R .
\end{equation}
The Hamiltonian term $K$ is scalar on each syndrome block. Here $x$ is a bond, $i=X,Z$, and $J_{xij}=P_{xi}\sum_s c_{xij}(s)\Pi_s$ with $P_{xi}$ the specified Pauli on that bond. We require
\[
 \sum_j|c_{xij}(s)|^2=\begin{cases}
 A_i&\text{if neither affected check is violated},\\
 H_i&\text{if exactly one is violated},\\
 B_i&\text{if both are violated},
 \end{cases}\qquad 0<A_i\le H_i\le B_i<\infty .
\]
The six rates are independent of $L$ and of position. The affected checks are the two incident stars for $Z$, or the two incident dual vertices for $X$. This includes a local thermal model in which creating a pair costs $\Delta_i$ and $A_i/B_i=\exp(-\beta\Delta_i)$. We use the rates, not a specific bath spectrum. A single-bond Pauli sends each syndrome block to one block. Transitions with the same Bohr frequency can therefore be grouped by multiplying the Pauli on the right by the sum of their initial syndrome projectors.

\subsection{Reduction on the encoded input}
Write $\mathcal N_{L,t}(M)=\exp(t\mathcal L)(VMV^\dagger)$. For any physical Pauli $E$ and any input operator $M$ on the code coordinates and a reference, let $M_E=(EV\otimes I)M(EV\otimes I)^\dagger$. Both sides of $M_E$ lie in the same syndrome block $s(E)$. The commutator in~\eqref{eq:gen} vanishes there, and each dissipative term, extended by the identity on the reference, is exactly
\[
 |c_{xij}(s(E))|^2\big(M_{P_{xi}E}-M_E\big).
\]
By linearity and uniqueness for a finite system of linear differential equations, the evolution is the average of $M_E$ under a classical Pauli walk starting at the identity. Its probabilities are independent of $M$. Overall phases, including signs from exchanging $X$ and $Z$, cancel. Modulo phases the generator is a sum of generators acting on separate coordinates, so the two error chains are independent. The argument applies to arbitrary input operators, including coherences between logical basis states.

\paragraph{Locality on the encoded input.}
Equation~\eqref{eq:gen} imposes locality on the Pauli action and its total rate. An individual coefficient $c_{xij}(s)$ could have a phase depending on a distant check. To give an explicitly local realization, let $\Pi^{xi}_m$ project onto the subspace with exactly $m$ violations among the two affected checks. This projector is a function of those two checks alone. Put
\[
 J^{\mathrm{loc}}_{xi}=P_{xi}\sum_{m=0}^2\sqrt{\gamma_i(m)}\,\Pi^{xi}_m,
 \qquad (\gamma_i(0),\gamma_i(1),\gamma_i(2))=(A_i,H_i,B_i).
\]
Replacing the jumps for each $(x,i)$ by this single jump and setting $K=0$ gives the same action on every syndrome-block-diagonal operator, hence the same encoded channel. The generators may act differently on coherences between distinct syndrome blocks.

In one sector suppress $i$. The state is an arbitrary binary edge vector $e$ on the primal or dual torus, initially zero. Its syndrome is the vertex boundary $\partial e$ over $\F_2$. Adding an edge $x$ toggles its two endpoints, at the rate specified above. The edge reference measure is
\[
 \pi(e)\propto b^{|\partial e|},\qquad b=\sqrt{A/B}.
\]
Indeed creation changes this weight by $b^2=A/B$, and hopping preserves it. Use independent rate-$\Gamma=2B$ Poisson attempts on each bond. At an attempt the kernel $U_x$ flips the bit with probability equal to the rate divided by $\Gamma$, and otherwise holds. Its two output probabilities are at least $\theta=A/(2B)$. The conditional Gibbs refresh $R_x$ resamples that bit given all other bits. Each conditional probability is at least $\kappa=A/(A+B)$. Detailed balance gives $U_x=\theta R_x+(1-\theta)V_x$ with $V_x$ a stochastic kernel preserving the reference. These statements also hold with arbitrary exterior edge bits fixed for updates inside a box.

\subsection{Information available to the reader}
\begin{figure}[tbp]
\centering\begin{tikzpicture}[plate]
\foreach \dx/\bit/\col/\tone/\chainname in {
  0/0/coast/marine/{(a) Direct chain},
  7.76/1/ember/rust/{(b) Chain across the seam}}{
  \begin{scope}[shift={(\dx,0)}]
    \node[tag] at (0,3.75) {\chainname};
    \begin{scope}[x=.652cm,y=.316cm]
      \fill[ivory] (0,0) rectangle (10,10);
      \foreach \j in {0,...,9}{
        \draw[mesh] (.5+\j,0)--(.5+\j,10) (0,.5+\j)--(10,.5+\j);}
      \draw[seam] (0,0)--(0,10) (10,0)--(10,10);
      \ifnum\bit=0
        \draw[strand=\col] (2.5,4.5)--(7.5,4.5);
      \else
        \draw[strand=\col] (0,4.5)--(2.5,4.5) (7.5,4.5)--(10,4.5);
      \fi
      \foreach \x/\v in {2.5/u,7.5/v}{
        \node[pin,minimum size=5.7mm,fill=ink,draw=white,
              line width=.72pt,text=white] at (\x,4.5) {$\v$};}
    \end{scope}
    \node[inner sep=0pt,text=\tone] at (3.26,-.48) {Cut parity $\bit$};
  \end{scope}}
\end{tikzpicture}
\caption{Error chains with boundary $\{u,v\}$. The dashed sides of each panel represent the same periodic seam. The cut parity counts crossings of this seam modulo two.}\label{fig:1}
\end{figure}
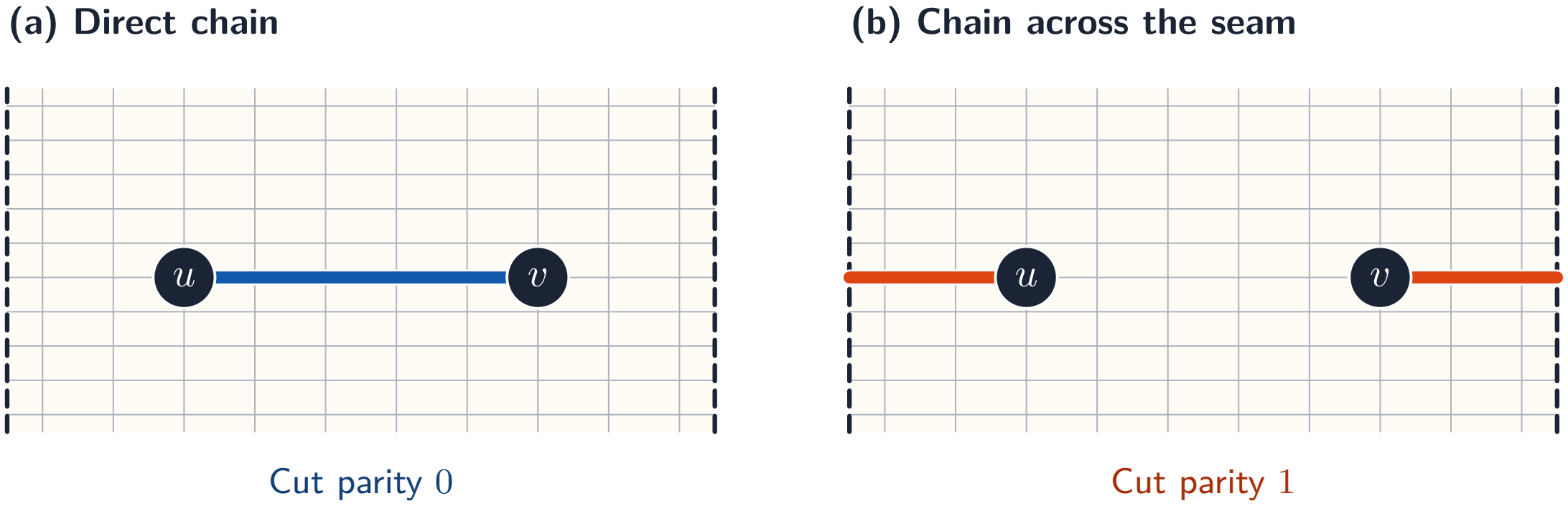

In each sector, choose a representative chain for each syndrome. Subtracting it from any chain with that syndrome leaves a cycle. The boundary and plaquette maps each have rank $L^2-1$, so cycles modulo plaquette boundaries have dimension two. The two winding parities can be measured by intersections with fixed dual cuts, with the primal and dual roles exchanged in the other sector. For example, take the direct path in Figure~\ref{fig:1}(a) as the representative of $\{u,v\}$. Subtracting it from the chain in panel~(b) cancels both defects and leaves a loop that winds once horizontally. The two chains thus have identical syndromes and different horizontal winding bits.

Changing the representative translates all labels in a syndrome row by the same vector. The joint four-bit label identifies one of the sixteen logical Paulis in the encoded basis, up to phase. If $V=V_0U$ for a standard encoding $V_0$ and a four-dimensional unitary $U$, we use the representatives $U^\dagger P U$ in place of the standard Paulis $P$. This simultaneous conjugation preserves trace orthogonality and the uniform Pauli average. With joint representative $T_s$ put $V_s=T_sV$ and denote the joint masses by $p_{s,P}$, $p_s=\sum_Pp_{s,P}$.

For a binary label vector $y$ and syndrome $u$ with joint law $p(u,y)$, define the character advantage
\[
 a_\chi=\sum_u\left|\sum_y\chi(y)p(u,y)\right|,
 \qquad \chi(y)=(-1)^{v\cdot y},\quad v\ne0.
\]
A translation of the labels in one row multiplies its inner sum by a sign, leaving $a_\chi$ unchanged. The optimal probability of predicting $\chi(y)$ from $u$ is $(1+a_\chi)/2$. Denote the maximum over the three nontrivial characters in sector $i$ by $a_{i,L}(t)$, or $a_L(t)$ in a single sector. For the joint law write $\Adv_L(t)$ for the maximum over all fifteen nontrivial characters.

Let $F_{\rm opt}(L,t)$ be the supremum, over all completely positive trace-preserving maps from the physical system back to four dimensions, of the overlap with the original normalized maximally entangled state after encoding, evolution and recovery on one half. We use the overlap without a square root. No intermediate intervention or access to the bath is allowed. Define the lifetime at threshold $1/16<f<1$ as
\[
 \tau_f(L)=\inf\{t\ge0:F_{\rm opt}(L,t)\le f\}.
\]
Optimal fidelity is nonincreasing because further evolution may be included in the reader. The threshold refers to the full two-qubit code.

\subsection{Uniform decay and accuracy thresholds}
\begin{theorem}\label{thm:main}
For the encoded channel above there exist $t_0<\infty$ and $\lambda>0$, depending only on the two rate triples, such that for all integers $L\ge2$ and $t\ge t_0$,
\begin{align*}
 \Adv_L(t)&\le12e^{-\lambda t},\\
 \tfrac1{16}\le F_{\rm opt}(L,t)&\le\tfrac1{16}(1+36e^{-\lambda t})^2,\\
 \|\mathcal N_{L,t}-\mathcal R_{L,t}\|_\diamond&\le72e^{-\lambda t},
 \qquad \mathcal R_{L,t}(M)=\Tr(M)\sum_s p_s\Pi_s/4 .
\end{align*}
The diamond norm has no factor of one half. In particular,
\[
 \sup_{L\ge2}\tau_f(L)\le
 \max\left\{t_0,\frac1\lambda\log\frac{36}{4\sqrt f-1}\right\}.
\]
\end{theorem}
\begin{corollary}[Fidelity threshold]\label{cor:accuracy}
Let $A_*=\min\{A_X,A_Z\}$ and $0<\varepsilon<3/16$. Then
\begin{equation}\label{eq:lifetime-both}
 \frac{1}{8A_*}\log\frac{3}{16\varepsilon}
 \ \le\ \sup_{L\ge2}\tau_{1/16+\varepsilon}(L)
 \ \le\ \max\left\{t_0,\frac1\lambda
       \log\frac{36}{\sqrt{1+16\varepsilon}-1}\right\}.
\end{equation}
For fixed rates, $\sup_{L\ge2}\tau_{1/16+\varepsilon}(L)=\Theta\!\left(\log(1/\varepsilon)\right)$ as $\varepsilon\downarrow0$.
\end{corollary}

For the replacement channel in Theorem~\ref{thm:main}, define
\[
 \Delta_L(t)=\|\mathcal N_{L,t}-\mathcal R_{L,t}\|_\diamond,\qquad
 \tau^\diamond_\varepsilon(L)=\inf\{t\ge0:\Delta_L(t)\le\varepsilon\}.
\]
Here $\mathcal R_{L,t}$ is specified by the actual syndrome law at time $t$.

\begin{corollary}[Uniform diamond-norm accuracy]\label{cor:diamond}
Let $A_*=\min\{A_X,A_Z\}$ and $0<\varepsilon<3/2$. Define the time for all sizes to reach the prescribed accuracy by
\[
 T_\diamond(\varepsilon)=
 \inf\{t\ge0:\sup_{L\ge2}\Delta_L(t)\le\varepsilon\}.
\]
Then $T_\diamond(\varepsilon)=\sup_{L\ge2}\tau^\diamond_\varepsilon(L)$ and
\[
 \frac{1}{8A_*}\log\frac{3}{2\varepsilon}
 \ \le\ T_\diamond(\varepsilon)\
 \le\ \max\left\{t_0,\frac1\lambda\log\frac{72}{\varepsilon}\right\}.
\]
In particular, $T_\diamond(\varepsilon)=\Theta(\log(1/\varepsilon))$ as $\varepsilon\downarrow0$ at fixed rates.
\end{corollary}

\noindent Section~\ref{sec:recovery} proves the theorem and both corollaries. The explicit lower bounds use $L=2$. The logarithmic orders persist if the sizes are restricted to $L\ge m$ for any fixed integer $m\ge2$.

\section{Conditional entropy on nested boxes}\label{sec:entropy}

We need local equilibration in a specific sense. Even if the entire history
outside a box is known, the sum of the costs of refreshing individual edge
bits deep inside the box should be small compared with its side length.
We use the conditional entropy and block comparison of Douglas and
Mghirbi~\cite{DM}. In place of a spatially varying time cut, we estimate
entropy entering through a deterministic shell. Translation invariance then
gives one observation time for all box centers.

\subsection{A single observation record for all shells}

Work in one sector, starting from the empty edge configuration. Let $r$ be
a positive integer and $L\ge 1000r$. Fix a lattice vertex as center and
let $S_j$ consist of both positive coordinate edges issued from each vertex
at periodic $\ell^\infty$ distance at most $j$ from the center. Throughout
this section the observation box is $\Lambda=S_{20r}$. Constants denoted
by $C,c>0$ may change from line to line and depend only on the rates.

At time $t$ reveal the attempt clocks up to $t$ everywhere and the outcomes
(flip or hold) up to $t$ outside $\Lambda$. Do not reveal the uniform marks
used to generate these outcomes. Write $\nu$ for the conditional law of the
current edge bits in $\Lambda$, and $\pi$ for their Gibbs law conditional
on the current exterior, which the record determines. Both laws are random.
Each center has its own record. All conditioning below uses the record of a single center.

For $S\subseteq\Lambda$ and $O=\Lambda\setminus S$, set
\begin{equation}\label{eq:box-kl}
 D_S=D(\nu\Vert\pi)-D(\nu_O\Vert\pi_O)
 =\sum_o\nu_O(o)D\bigl(\nu(\cdot\mid o)\Vert\pi(\cdot\mid o)\bigr),
\end{equation}
where the subscript $O$ denotes a true marginal, $D$ is relative entropy
with natural logarithms, and zero-mass terms are omitted. By the chain
rule $D_S$ is increasing under inclusion of $S$. Each Gibbs single-bit
conditional probability is at least $\kappa$, even after averaging over
unconditioned bits. Thus every conditional atom on $S$ has mass at least
$\kappa^{|S|}$ under the reference law, and $0\le D_S\le |S|\log(1/\kappa)$.
Use the convention
\[
 d_H^2(p,q)=\sum_z(\sqrt{p(z)}-\sqrt{q(z)})^2,\qquad
 h_x=d_H^2(\nu,\nu R_x),\quad x\in\Lambda.
\]
In particular, $h_x$ uses the same filter for all nested regions, not a
filter that changes with $j$. Put
\[
 F_j(t)=\E D_{S_j},\qquad H_j(t)=\E\sum_{x\in S_j}h_x.
\]

\begin{lemma}[Entropy entering through the boundary]\label{lem:box-drift}
For $5r\le j\le 10r$, the function $F_j$ is absolutely continuous and,
for almost every $t$,
\begin{equation}\label{eq:box-drift}
 F'_j(t)\le -\Gamma\theta H_j(t)
 +\Gamma\min\left\{Cr,\ M\E\sum_{x\in S_{j+1}\setminus S_j}\sqrt{h_x}\right\},
\end{equation}
where $M=2\sqrt{2}\,[4+2\log(1/\kappa)]$.
\end{lemma}

\begin{proof}
Fix the pre-attempt record and take $S=S_j$. At a hidden attempt on
$x\in S$, the filter becomes $\nu U_x$ and the $O$-marginal is unchanged.
The decomposition $U_x=\theta R_x+(1-\theta)V_x$ has both kernels
preserving $\pi$. Convexity and data processing give an entropy loss of
at least
\[
 \theta\bigl[D(\nu\Vert\pi)-D(\nu R_x\Vert\pi)\bigr]
 =\theta D(\nu\Vert\nu R_x)\ge\theta h_x.
\]
The equality follows by conditioning on all bits except $x$, and the
inequality follows from $-\log u\ge 1-u$ applied to square-root ratios.

A hidden update in $O$ sharing no vertex with $S$ does not read $S$.
For fixed remaining outer bits the reference law on $S$ is the same for
both values of the updated bit. The new conditional law on $S$ is a mixture
of the old ones, so convexity gives no increase on average over $O$.
At an observed attempt outside $\Lambda$, condition on the pre-attempt record. Write $\ell_y(o)$ for the likelihood of outcome $y$ given $O=o$ and $p_y$ for its probability given the record. Only edges in $O$ and the known exterior can affect this likelihood, since $S$ is separated from the exterior by a buffer. The outcome changes neither $\nu(\cdot\mid o)$ nor $\pi(\cdot\mid o)$ on $S$. With superscript $y$ denoting the updated laws, Bayes' rule gives
\[
 p_y\nu_O^y(o)=\nu_O(o)\ell_y(o),\qquad
 \sum_y p_y D_S^y
 =\sum_o\nu_O(o)\Big(\sum_y\ell_y(o)\Big)
       D\big(\nu(\cdot\mid o)\Vert\pi(\cdot\mid o)\big)=D_S .
\]
Thus an exterior observation has zero mean effect on this conditional entropy.

It remains to treat a hidden update in $O$ sharing a vertex with $S$.
Its edge $x$ belongs to $S_{j+1}\setminus S_j$. Put $\nu'=\nu U_x$.
Full relative entropy cannot increase, so the increase in $D_S$ is at most
\[
 D(\nu_O\Vert\pi_O)-D(\nu'_O\Vert\pi_O).
\]
The laws $\nu_O,\nu'_O$ have the same marginal on $O\setminus\{x\}$.
Consequently the last display is an average of differences
$D(p\Vert q)-D(p'\Vert q)$ for binary conditionals with $q_i\ge\kappa$.
There is no assumption that the observed marginal evolves autonomously.
The crude upper bound is $\log(1/\kappa)$. For a finer bound, the function
$u^2\log(u^2/q_i)$, extended continuously at zero, has derivative bounded
in absolute value on $[0,1]$ by $4+2\log(1/\kappa)$. Thus the binary
difference is at most $(M/2)d_H(p,p')$. Averaging and applying
Cauchy--Schwarz gives at most $(M/2)d_H(\nu_O,\nu'_O)$, since the
conditioning weights agree. By contraction under marginalization and
under $U_x$, and since $(\nu R_x)U_x=\nu R_x$,
\[
 d_H(\nu_O,\nu'_O)\le d_H(\nu,\nu')
 \le d_H(\nu,\nu R_x)+d_H((\nu R_x)U_x,\nu U_x)\le 2\sqrt{h_x}.
\]
The boundary contains $O(r)$ edges. Each clock has constant intensity
$\Gamma$, so silence conveys no information. At fixed finite $L$ the
bounded conditional entropy changes only at clock rings of finite total
rate. Integrating the conditional increments against their intensities
gives absolute continuity and~\eqref{eq:box-drift}.
\end{proof}

\subsection{A comparison with a cost exponential in block width}

\begin{lemma}\label{lem:box-comparison}
For every integer $1\le a\le r$ there are constants $C_{\mathrm{blk}},C_2,C_3>0$
independent of $a,r,L,t$ such that
\begin{equation}\label{eq:box-comparison}
 F_{10r}(t)\le C_2\exp(C_3a)H_{10r}(t)+C_{\mathrm{blk}} r^2/a.
\end{equation}
\end{lemma}

\begin{proof}
Condition first on all bits in $\Lambda\setminus S_{10r}$. Partition the
origins in $S_{10r}$ into rectangles of side lengths between $a$ and $2a$,
assigning both edges at each origin to its rectangle. Delete vertex factors
involving edges from two or more rectangles, retaining the fixed exterior
fields. The resulting normalized reference is a product $\prod_i q_i$.
For any law $\mu$ on the rectangles the chain rule and convexity imply
\[
 D\Bigl(\mu\Big\Vert\prod_i q_i\Bigr)
 \le \sum_i \E_{\mu} D\bigl(\mu_i(\cdot\mid\text{other rectangles})\Vert q_i\bigr).
\]
Indeed, in each chain-rule term one can further condition on all later
rectangles. Restoring deleted factors changes the log density ratio by at
most the sum of their log oscillations because the normalizing multiplier lies
between the minimum and maximum reweightings. In each conditional term
only factors touching that rectangle count. If $m$ vertex factors were deleted, restoring them costs at most
$m\log(1/b)$ for the joint law and $4m\log(1/b)$ in all the conditional terms together, since each factor touches at most four rectangles.
There are $O(r/a)$ grid lines of length $O(r)$, so $m=O(r^2/a)$. The total cost is at most $C_{\mathrm{blk}}r^2/a$.

Consider one rectangle, now writing $q,\mu$ for its true reference and
actual conditional laws. It has $n\le 8a^2$ bits. Set $u=\sqrt{\mu/q}$,
so $0\le u\le\kappa^{-n/2}$ and $\E_q u^2=1$. On this interval,
\[
 u^2\log u^2-u^2+1\le [2+n\log(1/\kappa)](u-1)^2.
\]
This follows by bounding the second derivative from above and expanding
at $1$, then taking the limit at zero. Since $\E_q(u-1)^2\le 2\Var_q u$,
we have $D(\mu\Vert q)\le C(1+n)\Var_q u$.

To estimate the variance, replace the bits of $X$ by those of $Y$ in
row order, processing the two directions at each origin consecutively.
Just before bit $i$, let $Z$ have the prefix of $Y$ and suffix of $X$,
and let $W$ have the complementary choice. At fixed $i$ this is a bijection
$(X,Y)\leftrightarrow(Z,W)$. All factors cancel in the ratio of pair
weights except those meeting both prefix and suffix. Such vertices lie
in the current row and the row immediately above it, at most $2(2a+1)$
vertices. This uses positive coordinate orientations and holds also with
fixed exterior bits. Hence
\[
 q(X)q(Y)\le b^{-4(2a+1)}q(Z)q(W).
\]
Use $2\Var_q u=\E_{q\otimes q}(u(X)-u(Y))^2$. Telescope over bits and
apply Cauchy--Schwarz. At step $i$ discard the restriction that the two
bits differ after bounding by the squared difference for a flip. Changing
variables and summing over $W$ gives, with $Z^i$ denoting the flipped state,
\[
 \Var_q u\le \frac n2 b^{-4(2a+1)}
 \sum_i\E_q\bigl(u(Z)-u(Z^i)\bigr)^2.
\]
On each two-point fiber the squared difference is at most $\kappa^{-2}$
times the conditional variance. Bound that variance by the mean squared
distance to the constant $\sqrt{\mu_{-i}/q_{-i}}$, where $-i$ denotes all
remaining rectangle bits. Integrating over $q$ gives exactly the squared
Hellinger distance of $\mu$ from its conditional refresh at $i$. Averaging
this cost over the actual values of all bits outside the rectangle restores
$h_i$. The refresh leaves those bits unchanged, so the two measures have
identical weights on these fibers. The polynomial factors in $a$ can be
absorbed in $C_2\exp(C_3a)$. Averaging over records proves the claim.
\end{proof}

\subsection{A deterministic shell and a common time}

\begin{lemma}[Common observation time]\label{lem:time}
For all sufficiently large integers $r$ and all $L\ge 1000r$, there is a
deterministic $t=t(L,r)\in[r,2r]$ such that for every center,
\[
 \E\sum_{x\in S_{5r}} h_x(t)\le C r/\log r.
\]
\end{lemma}

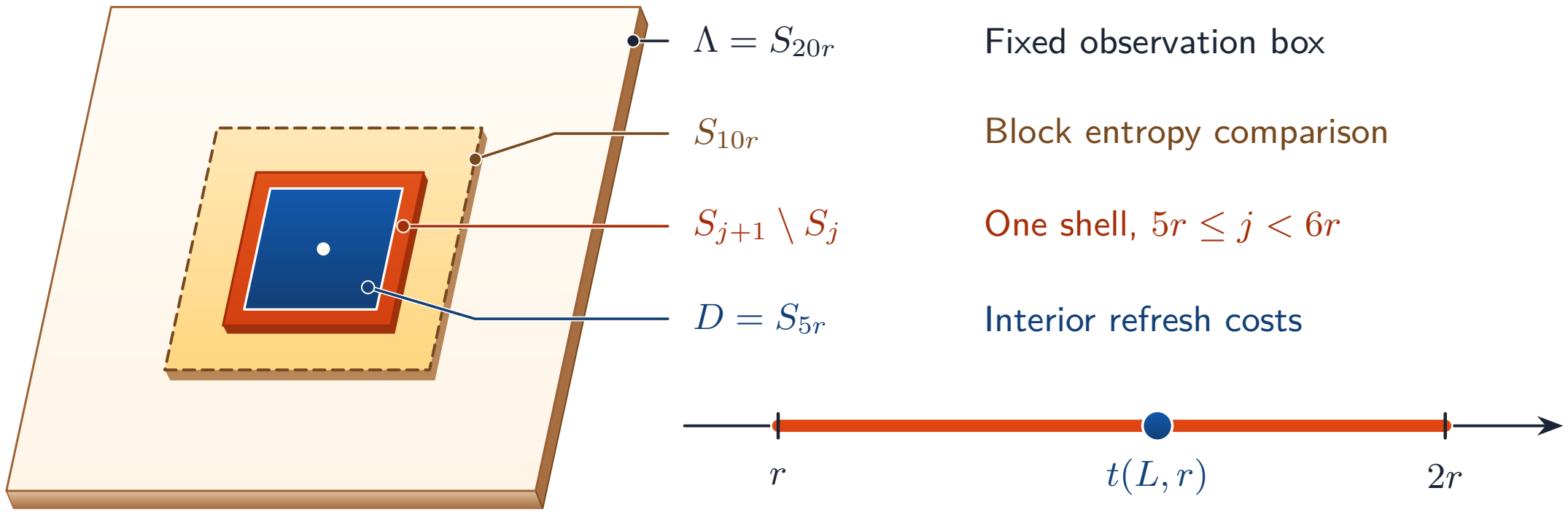
\begin{figure}[tbp]
\centering\begin{tikzpicture}[plate]
\begin{scope}[x=1cm,y={(.198cm,.914cm)}]
  \warmboard{4.80}{4.80}{4.5pt}
  \path[fill=clay!50!sand]
    ([xshift=1.4pt,yshift=-2.7pt]1.2,1.2)--([xshift=1.4pt,yshift=-2.7pt]3.6,1.2)--
    ([xshift=1.4pt,yshift=-2.7pt]3.6,3.6)--(3.6,3.6)--(1.2,1.2)--cycle;
  \path[window,top color=honey!40!ivory,bottom color=honey!76!ivory,draw=umber,line width=.75pt]
    (1.2,1.2)--(3.6,1.2)--(3.6,3.6)--(1.2,3.6)--cycle;
  \path[fill=rust!80!umber]
    ([xshift=1.1pt,yshift=-2.1pt]1.64,1.64)--([xshift=1.1pt,yshift=-2.1pt]3.16,1.64)--
    ([xshift=1.1pt,yshift=-2.1pt]3.16,3.16)--(3.16,3.16)--(1.64,1.64)--cycle;
  \path[top color=ember!90!honey,bottom color=ember!82!rust,draw=rust,line width=.6pt]
    (1.64,1.64)--(3.16,1.64)--(3.16,3.16)--(1.64,3.16)--cycle;
  \path[top color=coast,bottom color=marine,draw=white,line width=.6pt]
    (1.8,1.8)--(3,1.8)--(3,3)--(1.8,3)--cycle;
  \node[circle,inner sep=0pt,minimum size=3.4pt,fill=ivory] at (2.4,2.4) {};
  \coordinate (outer) at (4.8,4.464);
  \coordinate (comp) at (3.6,3.29);
  \coordinate (shell) at (3.08,2.626);
  \coordinate (cost) at (2.88,2.02);
\end{scope}
\foreach \p/\xx/\yy/\col in {outer/5.85/4.08/ink,comp/4.97/3.24/umber,shell/4.65/2.40/rust,cost/4.25/1.56/marine}{
  \draw[leader,draw=\col,preaction={draw=ivory,line width=1.28pt}]
       (\p)--(\xx,\yy)--(6.00,\yy);
  \node[circle,fill=\col,draw=ivory,line width=.38pt,inner sep=0pt,
    minimum size=3.26pt] at (\p) {};
}
\node[labeltext] at (6.22,4.08) {$\Lambda=S_{20r}$};
\node[labeltext,umber] at (6.22,3.24) {$S_{10r}$};
\node[labeltext,rust] at (6.22,2.40) {$S_{j+1}\setminus S_j$};
\node[labeltext,marine] at (6.22,1.56) {$D=S_{5r}$};
\node[labeltext] at (8.86,4.08) {Fixed observation box};
\node[labeltext,umber] at (8.86,3.24) {Block entropy comparison};
\node[labeltext,rust] at (8.86,2.40) {One shell, $5r\le j<6r$};
\node[labeltext,marine] at (8.86,1.56) {Interior refresh costs};
\draw[-{Stealth[length=2.35mm]},ink,line width=.72pt] (6.15,.59)--(14.12,.59);
\draw[strand=ember] (7.00,.59)--(13.05,.59);
\foreach \x/\s in {7.00/r,13.05/2r}{
  \draw[ink,line width=.85pt] (\x,.70)--(\x,.48);
  \node[inner sep=0pt] at (\x,.13) {$\s$};
}
\node[circle,inner sep=0pt,minimum size=7.7pt,top color=coast,bottom color=marine,
       draw=white,line width=.67pt] at (10.44,.59) {};
\node[inner sep=0pt,marine] at (10.44,.13) {$t(L,r)$};
\end{tikzpicture}
\caption{Nested edge sets and the observation interval. Each box represents the origins of its positively oriented edges. The highlighted shell is enlarged for clarity.}\label{fig:2}
\end{figure}

\begin{proof}
Combining the crude bound in~\eqref{eq:box-drift} with
\eqref{eq:box-comparison} and setting
$\lambda_a=\Gamma\theta\exp(-C_3a)/C_2$ gives
\[
 F'_{10r}\le -\lambda_a F_{10r}+\lambda_a C_{\mathrm{blk}}r^2/a+Cr.
\]
Since $F_{10r}(0)\le Cr^2$, integration yields
\[
 F_{10r}(r)\le Cr^2\exp(-\lambda_a r)+C_{\mathrm{blk}}r^2/a+Cr/\lambda_a.
\]
For $a=\lfloor(\log r)/(2C_3)\rfloor$ and large $r$, we have
$\lambda_a\ge c/\sqrt r$, whence $F_{10r}(r)\le Cr^2/\log r$.

Integrating the crude drift over $[r,2r]$ and using nonnegativity gives
$\int_r^{2r}H_{10r}(t)\,dt\le Cr^2$. The $r$ shells $S_{j+1}\setminus S_j$
with $5r\le j<6r$ are disjoint subsets of $S_{10r}$.

Any of these shells can serve as the boundary in the fine drift estimate.
As the nested boxes in Figure~\ref{fig:2} show, varying $j$ keeps the target
region $D=S_{5r}$ inside $S_j$ and the observation box $\Lambda$ fixed.
The costs $h_x$ thus come from a single conditional law. Averaging over the shells
gives a deterministic $j$ for which the time integral of the expected sum
of $h_x$ on the shell is at most $Cr$. By Cauchy--Schwarz in time,
space and probability,
\[
 \int_r^{2r}\E\sum_{x\in S_{j+1}\setminus S_j}\sqrt{h_x(t)}\,dt
 \le (Cr^2\cdot Cr)^{1/2}.
\]
Use the fine drift at this radius, $F_j(r)\le F_{10r}(r)$ and
$H_{5r}\le H_j$. Then
\[
 \Gamma\theta\int_r^{2r}H_{5r}(t)\,dt
 \le F_j(r)+Cr^{3/2}\le C r^2/\log r.
\]
A second average, now over $[r,2r]$, gives the time $t(L,r)$ marked in the figure. Translation invariance of the empty initial state and the clock law makes $H_{5r}(t)$ the same deterministic function at every center. Thus one time, chosen before sampling any history, works for all centers. The estimate need not hold for every realized record or at $2r$ itself. The two sectors may use different observation times.
\end{proof}

\section{Masked path translations}\label{sec:mask}

The local estimate of Lemma~\ref{lem:time} concerns single physical edges. We need to move a pair of endpoints a distance of order $r$ at small cost in probability. A direct telescoping estimate along the path would lose a factor of its length. We use the deletion of Gibbs factors from the conditional translation argument of Douglas and Mghirbi~\cite{DM}. In the binary toric code, a path prefix changes only two vertex factors. This allows us to use simple right-angle paths, cut them at randomly deleted vertices, and pay for the mean length of the segment containing an edge rather than the length of the entire path.

Fix an integer $r\ge 8$ large enough for Lemma~\ref{lem:time}, and suppose $L\ge\max\{r^2,1000r\}$. Write $k=\lfloor L/r\rfloor$. Partition each periodic axis into $k$ consecutive intervals of $r$ or $r+1$ vertices, adding one vertex to $L-kr<r\le k$ intervals. Use the same cuts in every row and column. The products of these intervals are the cells of a coarse $k\times k$ torus. Round each center down to an integer vertex in the corresponding lift. We orient each coarse edge in the positive coordinate direction, as an indexing convention only.

Take the common deterministic time $t=t(L,r)\in[r,2r]$ from Lemma~\ref{lem:time}. We draw one mask on the entire torus at this time. With $f(0)=1$, $f(1)=b$ and $\eta=b/2$, write
\[
 f(d)=\eta+\big(f(d)-\eta\big),\qquad d\in\{0,1\}.
\]
Conditional on the full physical configuration, independently mark a vertex with syndrome bit $d$ as \emph{deleted} with probability $\eta/f(d)$. This terminology refers to deleting the dependence of a Gibbs factor on $d$, not to erasing physical data. In particular the mask is generally correlated with the physical configuration.

\subsection{A fixed path in a conditional distribution}

For one coarse edge, center the boxes $D=S_{5r}$ and $\Lambda=S_{20r}$ at its source cell center. Fix the clock record and the exterior attempt outcomes through time $t$ as in Lemma~\ref{lem:time}. In the next lemma all probabilities are conditional on this record. The current exterior edge values are known. Let $e$ denote the interior edge values, $\nu$ their conditional law, and $\pi$ their Gibbs reference at the current exterior. For a mask $m$ put
\begin{equation}\label{eq:route-posterior}
 u=\sqrt{\nu/\pi},\quad \xi_m(e)=\pi(e)\Pr(m\mid e),\quad
 z_m=\sum_e\xi_m(e)u(e)^2,\quad p_m(e)=\xi_m(e)u(e)^2/z_m.
\end{equation}
Thus $z_m$ is the actual mask probability and $p_m$ the posterior distribution after revealing the mask. We have $\sum_m\xi_m=\pi$. Up to factors constant in $e$, the weight $\xi_m$ uses the constant $\eta$ at deleted vertices and $f(d)-\eta$ at the others. Each factor lies in $[\eta,1-\eta]$. These definitions allow $\nu$ to have zeros.

We identify a path with its binary edge vector and write $T_P v(e)=v(e+P)$ for translation of a function or mass function. Write $\TV(p,q)=\tfrac12\sum_e|p(e)-q(e)|$.

\begin{lemma}[Translation along a fixed path]\label{lem:fixed-route}
Let $P$ be a deterministic simple path in $D$ and let $\mathcal M_P$ be the masks deleting its two endpoints. Then
\begin{equation}\label{eq:route-fixed}
 \sum_{m\in\mathcal M_P} z_m\TV(p_m,T_Pp_m)^2
 \le C_{\mathrm{path}}\sum_{x\in P}h_x,\qquad
 C_{\mathrm{path}}=\frac{2(1-\eta)}{\eta^2\kappa(1-\kappa)}.
\end{equation}
\end{lemma}
\begin{proof}
For $m\in\mathcal M_P$, split $P$ at every deleted vertex into consecutive segments $I$. Flipping a segment toggles precisely its endpoint syndromes, so $T_I$ preserves $\xi_m$. The same holds for $T_P$. Write
\[
 \mathcal E_m(J)=\sum_e\xi_m(e)\big(u(e)-u(e+J)\big)^2.
\]
Factoring the difference of squares in~\eqref{eq:route-posterior} and using $\sum_e\xi_m(e)(u(e)+u(e+P))^2\le4z_m$ gives
\begin{equation}\label{eq:route-segments}
 z_m\TV(p_m,T_Pp_m)^2\le\mathcal E_m(P)\le\sum_I\mathcal E_m(I).
\end{equation}
For the second inequality take two commuting measure-preserving involutions $S,T$ and denote the values of $u$ at $e,Se,Te,STe$ by $a_0,a_1,a_2,a_3$. The sum of the four squared edge differences of this square minus the two squared diagonal differences equals $(a_0-a_1-a_2+a_3)^2$. Upon integration, the two diagonals each contribute the energy of $ST$, and each pair of parallel edges contributes twice the corresponding single energy. Iteration gives the claim without a factor counting the segments.

Within a segment $I$ of length $n$ let $p_x$ be its prefix strictly before edge $x$. Telescoping, Cauchy--Schwarz and a change of summation variable give
\[
 \mathcal E_m(I)\le n\sum_{x\in I}\sum_e\xi_m(e+p_x)\big(u(e)-u(e+x)\big)^2.
\]
A nonempty prefix starts at a deleted vertex, so at most one nonconstant factor changes. Hence $\xi_m(e+p_x)\le R_0\xi_m(e)$ with $R_0=(1-\eta)/\eta$. In particular, we do not assume invariance under prefix flips.

For fixed $x\in P$, let $N_x(m)$ be the length of its segment on $\mathcal M_P$, and zero otherwise. Under the original mask law at fixed $e$, count consecutive undeleted vertices from either end of $x$ outwards along $P$, stopping at the path endpoints. Each count has tail at level $j\ge1$ bounded by $(1-\eta)^j$ by simplicity and conditional independence. The sum of the two counts plus one bounds $N_x$. The conditional expectation of this upper bound is at most
$1+2\sum_{j\ge1}(1-\eta)^j=2/\eta-1$. Consequently
\[
 \sum_m\xi_m(e)N_x(m)\le (2/\eta)\pi(e).
\]
The prefix distortion was bounded \emph{before} averaging over masks, so the law in this estimate is not conditioned on a path having been selected. The sum over $m\in\mathcal M_P$ of the last expression in~\eqref{eq:route-segments} is thus at most
\[
 (2R_0/\eta)\sum_{x\in P}\sum_e\pi(e)\big(u(e)-u(e+x)\big)^2.
\]
On a single-edge fiber with conditional Gibbs probabilities $q,1-q$, the squared difference multiplied by $q(1-q)$ is the conditional variance of $u$. Here $q\in[\kappa,1-\kappa]$. Testing this variance against the constant $\sqrt{\nu_{-x}/\pi_{-x}}$ on that fiber and averaging over the other edges gives at most $h_x$ by the definition of $R_x$. This proves~\eqref{eq:route-fixed}.
\end{proof}

\subsection{One representative shared by all incident paths}

In each cell take its central square of $s\times s$ vertices, $s=\lfloor r/2\rfloor$, resolving ties deterministically. Independently permute these $n_0=s^2$ vertices uniformly in each cell, independently of the history and mask. A cell qualifies if at least $\eta n_0/2$ of them are deleted. Its representative is then the first deleted vertex in its permutation. All paths incident to a cell use the same representative, so their endpoints there cancel in pairs along any coarse cycle of qualifying cells.

For a coarse edge $i$ let $G_i$ denote qualification of both cells. On $G_i$ join their representatives by the simple path $w_i$ going first horizontally and then vertically, allowing a zero-length leg. Work in the rectangular lift of the two adjacent cells, also at periodic seams. All such paths lie in $D$. Set $w_i=0$ off $G_i$.

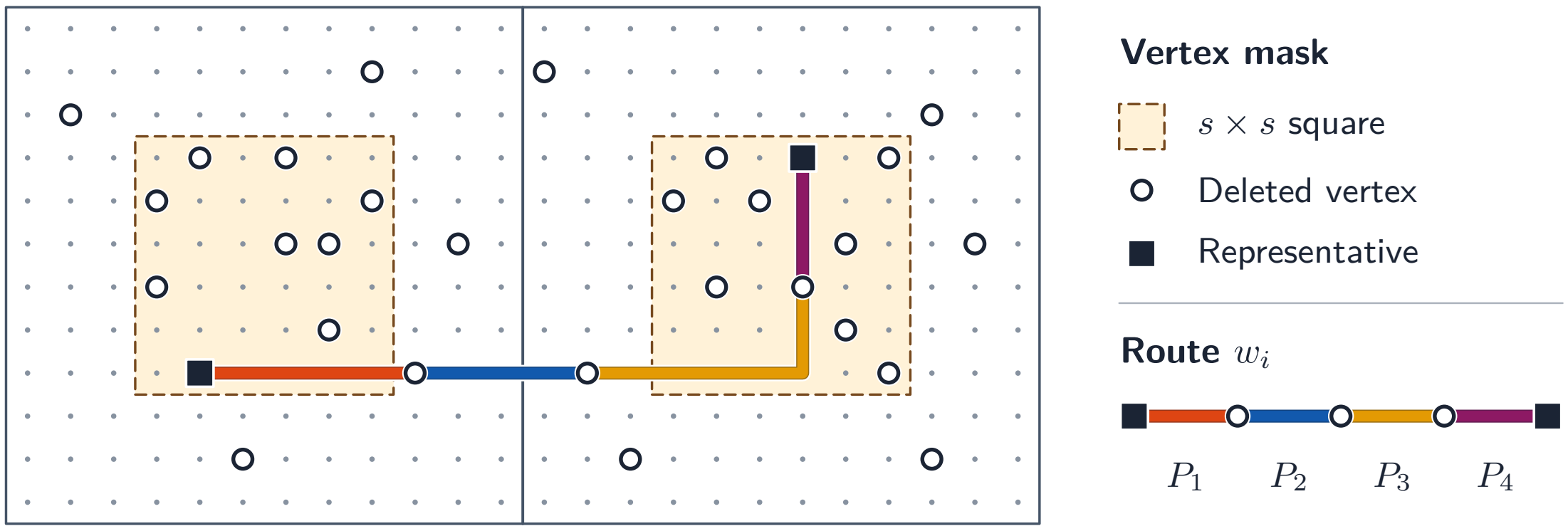
\begin{figure}[tbp]
\centering\begin{tikzpicture}[plate,
  segment/.style={draw=#1,line width=2.84pt,
    preaction={draw=white,line width=4.35pt},
    preaction={draw=#1!63!ink,line width=3.42pt}}]
\begin{scope}[x=1cm,y=1cm]
  \draw[slate,line width=.65pt] (0,0) rectangle (9.6,4.8);
  \draw[slate,line width=.73pt] (4.8,0)--(4.8,4.8);
  \foreach \a in {0,4.8}{
    \begin{scope}[shift={(\a,0)}]
      \path[window] (1.2,1.2)--(3.6,1.2)--(3.6,3.6)--(1.2,3.6)--cycle;
      \foreach \i in {0,...,11}{
        \foreach \j in {0,...,11}{
          \fill[cellink] (.2+.4*\i,.2+.4*\j) circle (.71pt);}}
    \end{scope}
  }
  \draw[segment=ember] (1.8,1.4)--(3.8,1.4);
  \draw[segment=coast] (3.8,1.4)--(5.4,1.4);
  \draw[segment=gold] (5.4,1.4)--(7.4,1.4)--(7.4,2.2);
  \draw[segment=mulberry] (7.4,2.2)--(7.4,3.4);
  \foreach \p in {(3.8,1.4),(5.4,1.4),(7.4,2.2),(1.4,3),(2.6,2.6),(3,1.8),(6.2,3),(7.8,1.8),(6.6,2.2),(.6,3.8),(4.2,2.6),(8.6,3.8),(5,4.2),(2.2,.6),(8.6,.6),(1.4,2.2),(1.8,3.4),(2.6,3.4),(3.4,3),(3,2.6),(6.6,3.4),(7,3),(7.8,2.6),(8.2,3.4),(8.2,1.4),(9,2.6),(5.8,.6),(3.4,4.2)}
    \node[maskpoint] at \p {};
  \foreach \p in {(1.8,1.4),(7.4,3.4)}
    \node[chosen] at \p {};
\end{scope}
\begin{scope}[shift={(10.34,.19)}]
  \node[tag] at (0,4.20) {Vertex mask};
  \path[window] (0,3.29) rectangle (.42,3.71);
  \node[maskpoint] at (.21,2.91) {};
  \node[chosen] at (.21,2.32) {};
  \node[labeltext] at (.72,3.50) {$s\times s$ square};
  \node[labeltext] at (.72,2.91) {Deleted vertex};
  \node[labeltext] at (.72,2.32) {Representative};
  \draw[gridink,line width=.48pt] (0,1.86)--(4.12,1.86);
  \node[tag] at (0,1.40) {Route $w_i$};
  \foreach \x/\col/\n in {0/ember/1,.96/coast/2,1.92/gold/3,2.88/mulberry/4}{
    \draw[segment=\col] (\x+.14,.81)--(\x+1.10,.81);
    \node[inner sep=0pt] at (\x+.62,.25) {$P_{\n}$};
  }
  \foreach \x in {1.10,2.06,3.02} \node[maskpoint] at (\x,.81) {};
  \foreach \x in {.14,3.98} \node[chosen] at (\x,.81) {};
\end{scope}
\end{tikzpicture}
\caption{Squares mark the representatives and circles the other deleted vertices. The strip on the right shows the four segments of $w_i$ in order from the left cell to the right.}\label{fig:3}
\end{figure}

\begin{lemma}[Cost per coarse edge]\label{lem:edge-cost}
Uniformly in the coarse edge, with the box record now also averaged out,
\begin{equation}\label{eq:route-delta}
 \Pr(G_i^c)+\E\big[\mathbf{1}_{G_i}\TV(p_m,T_{w_i}p_m)\big]
 \le \delta(r):=2\exp(-\eta s^2/8)+\sqrt{\frac{12C_{\mathrm{path}} C}{\eta^2\log r}},
\end{equation}
where $C$ is the constant in Lemma~\ref{lem:time}.
\end{lemma}
\begin{proof}
Conditional on the configuration, the deletion count dominates a binomial variable of parameters $n_0,\eta$. A multiplicative Chernoff bound and a union bound give the first term.

For the second term, fix the box record. In Figure~\ref{fig:3}, three interior deletions split $w_i$ into four segments. Flipping $P_3$ toggles both path edges at the bend, leaving the syndrome there unchanged. Only its two deleted endpoints change syndrome, so the flip preserves $\xi_m$.

Since $w_i$ depends on the mask, we apply Lemma~\ref{lem:fixed-route} to each fixed candidate path $P_{ac}$ separately. Given $m$ on $G_i$, the pair $a,c$ can be selected only if both are deleted, and then with probability at most $4/(\eta^2n_0^2)$. Revealing the independent permutations leaves $p_m$ unchanged. Thus
\begin{align*}
 \E_{m,\mathrm{perm}}[\mathbf{1}_{G_i}\TV(p_m,T_{w_i}p_m)^2]
 &\le \frac{4}{\eta^2n_0^2}\sum_{a,c}\sum_{m\in\mathcal M_{P_{ac}}}
 z_m\TV(p_m,T_{P_{ac}}p_m)^2\\
 &\le \frac{4 C_{\mathrm{path}}}{\eta^2s}\sum_{x\in D} h_x .
\end{align*}
A horizontal edge can occur only in the source row, and a vertical edge only in the destination column. Each condition holds for at most $1/s$ of the $n_0^2$ pairs. This count averages over representatives without conditioning on a neighboring test's success. Now average over records and use Lemma~\ref{lem:time}, $s\ge r/3$, and Cauchy--Schwarz.
\end{proof}

\section{Simultaneous resampling and logical cycles}\label{sec:sync}

The estimate~\eqref{eq:route-delta} is marginal. Multiplying success probabilities around a prescribed winding path would not suffice, even for independent tests. We specialize the simultaneous loop averaging construction of Douglas and Mghirbi~\cite{DM} to binary translations. We use a direct bounded-dependence contour estimate rather than stochastic domination by a product law.

\begin{proposition}[Spatial decay at fixed time]\label{prop:space}
In one sector with fixed rates there exist integers $r,L_0$ such that, for every $L\ge L_0$ and every $t'\ge 2r$,
\[
 a_L(t')\le \frac83 k^2 2^{-k},\qquad k=\lfloor L/r\rfloor.
\]
The joint law of the sector syndrome and its two-bit winding label dominates a subprobability of mass at least $1-\tfrac83 k^2 2^{-k}$ that assigns equal mass to the four labels within each syndrome.
\end{proposition}

\subsection{Resampling complete interior histories}

Let $X$ consist of the clocks through the deterministic time $t$, all attempt outcomes (including holds), the mask and the cell permutations. It does not include the uniforms that generated the outcomes or mask. Each test has an independent fair bit $z_i$ and two fresh independent uniform seeds, one for acceptance and one for conditional sampling. All are independent of $X$. Initially regard the entire vector $z$ as fixed.

A test for edge $i$ holds fixed the clocks, mask, permutations and all outcomes outside its box $\Lambda$. It fails without changing anything if $G_i$ does not hold. Otherwise let $\mu_h$ be the conditional probability of an interior outcome history $h$, and $a_e$ the total mass of histories having interior net value $e$. Thus $a_e=p_m(e)$ from~\eqref{eq:route-posterior}. With $w=w_i$ put
\[
 m_e=\min(a_e,a_{e+w}).
\]
At a net value $e$ of positive mass declare success with probability $m_e/a_e$. On failure or when $z_i=0$, do nothing. On success with $z_i=1$, replace the entire interior history by a sample with probabilities $\mu_{h'}/a_{e+w}$ on the fiber of $e+w$. Zero-mass target fibers never require sampling. Use any fixed local default on null inputs.

For $z_i=1$, the mass of history $h$ of net value $e$ after this operation is
\[
 \mu_h(1-m_e/a_e)+m_{e+w}\mu_h/a_e=\mu_h.
\]
For $z_i=0$ invariance is immediate. Thus each fixed-bit kernel preserves the joint law of $X$. On $G_i$ the conditional failure probability for either bit is $1-\sum_e m_e=\TV(p_m,T_wp_m)$. Every deterministic sequence of bit choices therefore preserves the law after each prefix of tests, even with overlapping boxes. By Lemma~\ref{lem:edge-cost}, any particular test fails with probability at most $\delta(r)$ under any such sequence.

\paragraph{Locality of the conditional sampler.}
Replay a candidate interior history $h$ together with the fixed exterior outcomes. For attempt $a$ on bond $x_a$ write $o_a(h)=1$ for a flip and $0$ for a hold. Let $e_{a-}(h)$ be the configuration just before the attempt and let $r_a(h)$ be its flip rate divided by $\Gamma$. This probability reads only edges in $R_a$, the union of the two endpoint stars of $x_a$, including $x_a$ itself. Write $I(v)$ for the incident edges of $v$ and $M_v(m_v\mid d)$ for the mask likelihood at a vertex with defect bit $d$. With the clocks, mask, permutations and exterior outcomes fixed, the history likelihood factors as
\[
 \mu_h \ \propto\
 \prod_{a:\,R_a\cap\Lambda\ne\varnothing}
   r_a(h)^{o_a(h)}(1-r_a(h))^{1-o_a(h)}
 \prod_{v:\,I(v)\cap\Lambda\ne\varnothing}
   M_v\big(m_v\mid(\partial e_t(h))_v\big).
\]
Here $r_a(h)$ is evaluated at $\partial e_{a-}(h)$. The proportionality constant normalizes over $h$. In particular, an exterior attempt that reads the box contributes a likelihood factor even when its recorded outcome is a hold. Every omitted factor is constant in $h$ because an edge's value at any time is determined by that edge's own earlier outcomes.

An exterior attempt reading the box lies at most one step from it in the edge-origin metric. Its factor reads at most one step further. The final mask factors satisfy the same bound. We can enumerate interior histories in local clock order and sample by cumulative probabilities, without global clock indices. A read radius $22r$ about the source center suffices, including both cell permutations. Only outcomes within radius $20r$ are rewritten. The mask and the routes stay fixed.

\subsection{A guarantee independent of the fair bits}

Index tests by source cell and direction. Join tests whose sources have periodic maximum distance at most $50$ in coarse units. This includes all overlapping read regions because coarse distance $d$ gives fine center distance between $(d-1)r$ and $(d+1)(r+1)$. Greedily color with $Q=2\cdot101^2$ colors and apply tests in color order. Tests of the same color have disjoint read regions. Direct every conflict from earlier to later color. The ancestor set $A_j$ and descendant set $B_j$, both including $j$, have size at most $N=2(2R+1)^2$ with $R=50Q$, since directed paths have fewer than $Q$ steps.

\begin{figure}[tbp]
\centering\begin{tikzpicture}[plate]
\node[tag] at (.06,4.59) {(a) Conflicts in color order};
\node[tag] at (7.80,4.59) {(b) Two winding directions};
\foreach \x/\y/\n in {.46/3.32/a,.46/1.41/b,2.35/1.41/c}{
  \node[pin] (\n) at (\x,\y) {$\n$};}
\foreach \x/\y/\n in {4.32/3.32/d,6.22/1.41/j}{
  \node[pin,draw=ember,fill=peach,text=rust,line width=1pt] (\n) at (\x,\y) {$\n$};}
\node[pin,fill=rust,draw=rust,text=white] (i) at (2.35,3.32) {$i$};
\foreach \p/\q in {a/i,b/c,c/j} \draw[flow,line width=.93pt] (\p)--(\q);
\draw[flow,draw=ember,line width=1.55pt] (i)--(d);
\draw[flow,draw=ember,line width=1.55pt] (d)--(j.106);
\draw[flow,draw=ember,line width=1.55pt] (i)--(j.144);
\node[inner sep=0pt] at (3.35,.31){$\textcolor{rust}{B_i=\{i,d,j\}},\qquad
                                    \textcolor{marine}{b,c\in A_j\setminus B_i}$};
\begin{scope}[shift={(7.76,.16)},x=1.087cm,y=.64cm]
  \fill[ivory] (0,0) rectangle (6,6);
  \begin{scope}[shift={(.5,.5)}]
    \foreach \j in {0,...,5}
       \draw[mesh] (\j,-.5)--(\j,5.5) (-.5,\j)--(5.5,\j);
    \draw[ember,line width=2.9pt] (-.5,2)--(1,2)--(1,3)--(4,3)--(4,2)--(5.5,2);
    \draw[coast,line width=2.40pt,dash pattern=on 5.25pt off 4.5pt]
       (2,-.5)--(2,1)--(3,1)--(3,4)--(2,4)--(2,5.5);
    \foreach \x in {0,...,5}{\foreach \y in {0,...,5}{
       \node[circle,fill=ink,draw=white,line width=.36pt,
             inner sep=0pt,minimum size=3.35pt] at (\x,\y) {};}}
  \end{scope}
\end{scope}
\end{tikzpicture}
\caption{Local tests and safe cycles. (a) Arrows point from earlier to later tests in the color order. (b) Matching stubs on opposite sides of the coarse grid are identified. The panels depict separate examples.}\label{fig:4}
\end{figure}
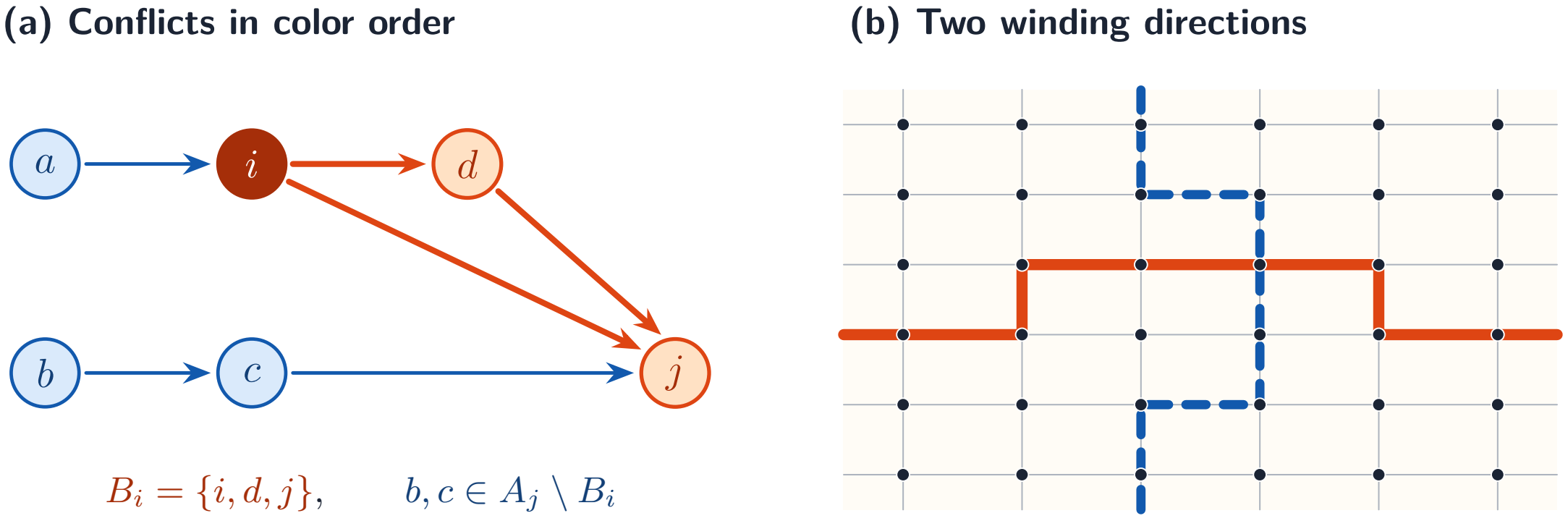

Fix the initial data and all non-bit seeds. By induction on the colors the success indicator $f_j(z)$ depends only on bits in $A_j$ because every preceding test that can change its inputs is an ancestor. The test can thus be replayed on that ancestor subgraph alone. Call $i$ provisionally unsafe if for some $j\in B_i$ and some assignment of bits on $A_j$ the test $j$ fails. In Figure~\ref{fig:4}(a), for example, $j$ is a descendant of $i$ but can also receive input along $b\to c\to j$. Checking $i$ therefore requires varying the bits at $b$ and $c$ even though neither lies in $B_i$.

For each assignment on $A_j$ take a deterministic extension to all tests. The preceding invariance argument applies separately to each extension. A union bound gives
\[
 \Pr(i\text{ provisionally unsafe})\le N2^N\delta(r).
\]
This definition inspects all counterfactual assignments, not the actual bits. It therefore leaves the entire vector of actual bits independent and fair.

Let $E(z)$ be the final net edge vector after resampling. If $z,z'$ differ only on provisionally safe indices, every success indicator agrees. A test with no changed ancestor sees no change, and a test with a changed ancestor is successful for every assignment. Each changed index itself succeeds. As test $j$ adds precisely $z_j f_j(z)w_j$ to the net vector over $\mathbb F_2$, we have
\begin{equation}\label{eq:route-safety}
 E(z)+E(z')=\sum_i(z_i+z'_i)w_i.
\end{equation}

\subsection{Localizing the initial history}

The original outcomes in $X$ are not independent. Use as primitive randomness the independently marked Poisson clocks on physical edges, independent vertex uniforms for the mask, independent permutations in cells and the two test seeds at each coarse edge. For the guarantee at $i$ the required tests belong to the union of $A_j$ over $j\in B_i$. Their sources are within coarse distance $2R$. All required original data, including incident edges for the mask, lie within fine radius $Ur$ with $U=4R+40$.

Choose an integer $J>\max\{2,28\exp(1)\Gamma\}$ and set $W=U+J+3$. Discard the guarantee at $i$ if the radius-$Wr$ region contains a sequence of $Jr$ attempts through time $t$ in strictly increasing order, on consecutive edges that coincide or share a vertex. This test uses clocks alone. When it passes, the required original outcomes can be generated from the region's primitive randomness. A backward dependency trace escaping it would already contain such a chain inside it. The initial configuration is deterministic. This guard never changes which resampling tests are executed and does not require any other guard to pass.

There are at most $2(2Wr+1)^2$ starting edges and at most seven choices per subsequent step. For a fixed list of $n$ edges the expected number of ordered attempt tuples is $(\Gamma t)^n/n!$, by the Poisson factorial moment formula, also with repeated edges. Since $t\le 2r$, the probability of discarding by the guard is bounded by
\[
 2(2Wr+1)^2\left(\frac{14\exp(1)\Gamma}{J}\right)^{Jr}
 \le 2(2Wr+1)^2 2^{-Jr}.
\]
Call the remaining guaranteed edges safe and all other edges bad. Each bad indicator is now a function of primitive randomness within radius $Wr$, independent of the fair bits. It can share randomness with at most $D_0=2(4W+11)^2$ other indicators, by the coarse-to-fine distance bound. Importantly, $D_0$ is fixed before choosing $r$. By~\eqref{eq:route-delta} choose a fixed integer $r$ large enough that
\[
 N2^N\delta(r)+2(2Wr+1)^2 2^{-Jr}\le p:=6^{-(D_0+1)}.
\]
Finally take $L_0\ge\max\{r^2,1000r,(4W+20)r\}$. These constants serve only to establish finiteness.

\subsection{From coarse cycles to logical translations}

\begin{proof}[Proof of Proposition~\ref{prop:space}]
If the cycles of the safe graph do not span both binary homology directions, a nonzero linear combination of the two cut cochains vanishes on every safe cycle. Its restriction to the safe graph is a gradient. Integrate it on a spanning tree of each component and use the cycle condition on the other edges. Extend the potential over isolated vertices. Adding its gradient to the cut combination gives a nontrivial cocycle supported on bad edges. Its dual is an even subgraph, hence decomposes into simple cycles, at least one homologically nontrivial and thus of length at least $k$.

On any specified simple dual cycle of length $n$, greedily select at least $n/(D_0+1)$ edges with disjoint primitive randomness. The probability that all crossed edges are bad is at most $p^{n/(D_0+1)}=6^{-n}$. There are at most $4k^2 3^{n-1}$ nonbacktracking walks of length $n$. Thus the probability of deficient rank is at most
\[
 \sum_{n\ge k}4k^2 3^{n-1}6^{-n}=\tfrac83 k^2 2^{-k}.
\]

For each qualifying cell $v$ fix a chain $c_v$ inside the cell from the representative to its integer center. Join centers of adjacent cells by the standard coordinate segment $\ell_{uv}$ in their two-cell lift. For a safe edge $uv$ the chain
\[
 w_{uv}+c_u+\ell_{uv}+c_v
\]
has zero boundary in a contractible rectangle. On any coarse even subgraph the connectors cancel in pairs. The center grid winds once along each coordinate direction, so the fine routes preserve the coarse homology, including across the periodic seams.

Let $\mathcal U$ collect the marked physical clocks, the mask uniforms, the permutations and all test seeds, excluding the fair bits $z$. The safe set $G$ and the event $\mathcal C$ that its cycles have full homology rank are determined by $\mathcal U$. Condition on
\[
 \mathcal F=\sigma\big(\mathcal U,(\mathbf 1_{\{i\notin G\}}z_i)_i\big).
\]
Since $z$ is independent of $\mathcal U$, the bits on $G$ remain independent and fair given $\mathcal F$. Let $(S,Y)$ denote the sector syndrome and winding label after resampling. Adding the indicator of a safe cycle permutes the remaining bit assignments. By~\eqref{eq:route-safety} it fixes $S$ and translates $Y$ by the cycle's homology. In Figure~\ref{fig:4}(b), the solid cycle adds $(1,0)$ and the dashed cycle adds $(0,1)$. The four combinations of these flips preserve conditional probability and reach all four labels at fixed syndrome. More generally, on $\mathcal C$ the cycle translations span $\mathbb F_2^2$, so for every $s,y$,
\[
 \Pr(S=s,Y=y\mid\mathcal F)=\tfrac14\Pr(S=s\mid\mathcal F)
 \qquad\text{on }\mathcal C.
\]
The unconditional law of $(S,Y)$ is the physical law by fixed-bit invariance. Its subprobability contributed by $\mathcal C$ has masses $\Pr(\mathcal C,S=s)/4$ at $(s,y)$. For any nontrivial character put
$v_s=\E[\mathbf 1_{\{S=s\}}\chi(Y)\mid\mathcal F]$. Since $v_s=0$ on $\mathcal C$ and $|v_s|\le\Pr(S=s\mid\mathcal F)$, we obtain
\[
 a_\chi=\sum_s|\E v_s|
 \le\E\!\left[\mathbf 1_{\mathcal C^c}\sum_s|v_s|\right]\le\Pr(\mathcal C^c).
\]
This bounds the average bias even if rank deficiency has high conditional probability at a rare syndrome.

For later times couple paired assignments with the same fresh clocks and acceptance uniforms. Equal syndromes give identical flip decisions at every attempt, so the net chain difference is preserved. The uniform component persists from the selected time $t\in[r,2r]$ through $2r$ and thereafter.
\end{proof}

\section{A twisted spectral bound and uniform decay}\label{sec:spectral}

Proposition~\ref{prop:space} gives a bound that improves as the lattice grows but, at a fixed size, does not go to zero with time. We now derive a complementary estimate. Its cost for starting at the empty syndrome is exponential in the area, but its decay rate grows at least linearly in the side length. This will suffice because we need the estimate only when $L$ is at most a suitable multiple of $t$.

\subsection{The signed evolution on syndromes}

Work in one sector. Write $s^x$ for the syndrome obtained by toggling the endpoints of edge $x$, and $c_x(s)$ for its flip rate. We can use raw cut parities as the two-bit label. Replacing them by homology relative to a chosen syndrome representative introduces only a syndrome-dependent sign in each character. Such a sign disappears on taking the absolute value at each syndrome. Use straight cuts, with one marked horizontal edge per row for the first cut and one marked vertical edge per column for the second. Let $\sigma_x\in\{-1,1\}$ be the multiplier of a fixed nontrivial character $\chi$ on flipping $x$. Define
\[
 (Q_\chi f)(s)=\sum_x c_x(s)\big[\sigma_x f(s^x)-f(s)\big].
\]
Only the off-diagonal contributions carry a sign. In particular, parallel edges at $L=2$ are separate summands, even when their endpoints coincide as unordered pairs.

Let $S_t$ and $Y_t$ denote the syndrome and raw label, respectively. Conditioning on the first jump, or differentiating at time zero and using the Markov property, gives
\[
 (e^{tQ_\chi} f)(s)=\E_{s,0}\big[\chi(Y_t) f(S_t)\big].
\]
Here the second initial coordinate denotes a label counter started at zero. The syndrome process has rates independent of that counter. At the empty syndrome the supremum over real $|f|\le 1$ of the absolute value on the left is exactly the advantage for $\chi$. The maximizing function chooses the sign of the signed mass separately at each terminal syndrome.

Use the probability measure $\mu(s)=b^{|s|}/Z$ on even syndromes, where $Z$ normalizes the weights. Detailed balance and the equality of the forward and reverse signs make $Q_\chi$ self-adjoint on $L^2(\mu)$, though it need not be a Markov generator. Its form is
\begin{equation}\label{eq:signed-form}
 -\langle f,Q_\chi f\rangle_\mu
 =\frac12\sum_s\mu(s)\sum_x c_x(s)\big(f(s)-\sigma_x f(s^x)\big)^2.
\end{equation}

\begin{lemma}\label{lem:twist-gap}
For every nontrivial character and $L\ge 2$,
\[
 -Q_\chi\ \ge\ g L I,\qquad
 g=\frac{2A}{A+B}\min\{A+B,2H\}.
\]
\end{lemma}
\begin{proof}
Suppose the horizontal direction is twisted, interchanging the axes if necessary. Retain just the horizontal edges in~\eqref{eq:signed-form}. Fix a row and condition on all syndrome bits outside it. The parity on the row is then fixed. Choose a bit string $d$ of this parity and parametrize the row by $L$ auxiliary edge bits $y$:
\[
 s_j=d_j\oplus y_{j-1}\oplus y_j,\qquad j\in\mathbb Z/L\mathbb Z.
\]
Every allowed row has two preimages. Specifying $y_0$ determines all the others recursively, and the parity constraint ensures consistency. These preimages are complements. The measure $\nu(y)\propto b^{\sum_j s_j}$ projects to the conditional row law. Number the unique negatively signed horizontal edge in this row by zero. The lift
\[
 F(y)=(-1)^{y_0} f(s(y))
\]
has mean zero under $\nu$ by complementation. Its second moment is the conditional second moment of $f$. A single-bit flip at $j$ produces exactly the squared difference in the corresponding signed row term.

For clarity we give the contraction argument for the one-dimensional heat bath, including the arbitrary parity background $d$. For the classical spin dynamics see~\cite{Glauber}. Resample each $y_j$ at unit rate from its conditional law. Its two preferred values are $y_{j-1}\oplus d_j$ and $y_{j+1}\oplus d_{j+1}$. If $m$ of them are one, the conditional probability of one is
\[
 \frac{b^{2-m}}{b^m+b^{2-m}}=\frac{2A+(B-A)m}{2(A+B)},\qquad m=0,1,2.
\]
Couple two copies by common clocks and common uniform marks. At an update the probability of a new discrepancy is at most $(B-A)/(2(A+B))$ times the number of disagreeing preferences. Each existing discrepancy contributes to two preferences in the sum over sites, with multiplicity even at $L=2$. Thus at Hamming distance $D$ the drift is at most $-2AD/(A+B)$. The expected distance contracts by the factor $e^{-2At/(A+B)}$. Applying the coupling to differences of function values gives the same contraction of the Hamming Lipschitz seminorm. Applying this to a nonconstant eigenfunction of the finite reversible heat bath gives a gap of at least $2A/(A+B)$.

For zero, one and two defects, respectively, the heat-bath flip rates are $A/(A+B)$, $1/2$ and $B/(A+B)$. The corresponding physical rates are at least these rates multiplied by $\min\{A+B,2H\}$. The form comparison applied to $F$ therefore bounds the conditional row energy below by $g$ times its second moment. Average over the exterior and sum over the $L$ rows. This counts each horizontal edge once and requires neither independence of the rows nor commutation of their dynamics.
\end{proof}

\subsection{Combining the two estimates}

Point evaluation at the empty syndrome has norm $\sqrt Z$ on $L^2(\mu)$. Since $Z\le(1+b)^{L^2}$ and $\|f\|_{2,\mu}\le1$ for $|f|\le1$, Lemma~\ref{lem:twist-gap} yields
\begin{equation}\label{eq:twisted-time}
 a_L(t)\le \sqrt Z\,e^{-gLt}\le \exp(bL^2/2-gLt).
\end{equation}
\begin{figure}[tbp]
\centering\begin{tikzpicture}[plate]
\path[fill=peach!65!honey!73!white]
   (3,1.05)--(13.45,4.7075)--(13.45,5.12)--(3,5.12)--cycle;
\path[fill=coast!25!white]
   (3,1.05)--(13.45,4.7075)--(13.45,0)--(3,0)--cycle;
\path[fill=gridink!18!white] (0,0) rectangle (3,5.12);
\draw[line width=1pt,dash pattern=on 3.6pt off 2.5pt,slate]
   (3,5.12)--(3,-.16) node[below=1.5pt,inner sep=.5pt,ink] {$t_{\rm s}$};
\draw[slate!75!white,line width=.70pt] (0,0)--(3,1.05);
\draw[ink,line width=1.12pt] (3,1.05)--(13.45,4.7075)
   node[pos=.48,above=2pt,sloped] {$bL=gt$};
\draw[-{Stealth[length=2.6mm]},line width=.9pt] (0,0)--(14.08,0)
   node[right=2.4pt,inner sep=0pt] {$t$};
\draw[-{Stealth[length=2.6mm]},line width=.9pt] (0,0)--(0,5.52)
   node[above=2.6pt,inner sep=0pt] {$L$};
\node[align=center,slate] at (1.50,2.92) {Before the\\uniform bound};
\node[tag,rust] at (3.70,4.30) {Spatial estimate};
\node[labeltext,ink] at (3.70,3.53) {$\displaystyle a_L(t)\le \tfrac83 k^2 2^{-k}$};
\node[tag,marine] at (8.30,1.72) {Spectral estimate};
\node[labeltext,ink] at (8.30,.98) {$\displaystyle a_L(t)\le e^{-gLt/2}$};
\end{tikzpicture}
\caption{Choice of estimate in one sector. The vertical dashed line marks the starting time $t_{\rm s}$ for the uniform bound. The diagonal determines which estimate the proof uses.}\label{fig:5}
\end{figure}
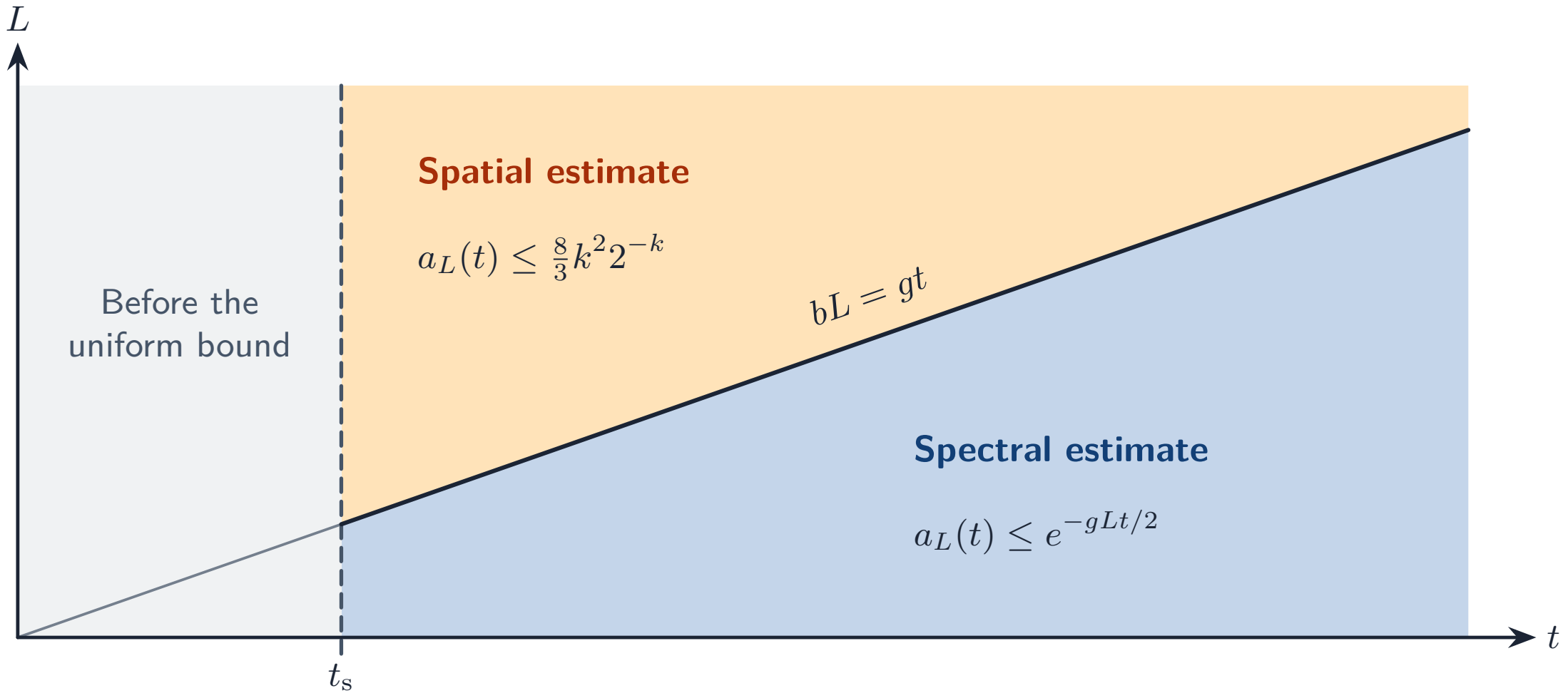
Take $r,L_0$ from Proposition~\ref{prop:space}, increasing $L_0$ to at least $6r$. Set
\[
 t_{\rm s}=\max\{2r,bL_0/g\},\qquad
 \lambda_{\rm s}=\min\{g,\,g\log(4/3)/(br)\}.
\]
For fixed $t\ge t_{\rm s}$, a vertical slice of Figure~\ref{fig:5} covers all sizes $L\ge2$. On or below the diagonal $bL=gt$, the prefactor in~\eqref{eq:twisted-time} satisfies $\sqrt Z\le e^{bL^2/2}\le e^{gLt/2}$. The remaining decay gives $a_L(t)\le e^{-gLt/2}\le e^{-gt}$.

Above the diagonal, $L>gt/b\ge L_0$ and $k=\lfloor L/r\rfloor>gt/(br)-1$. This lower bound on $k$ converts the spatial decay in Proposition~\ref{prop:space} into exponential decay in time. For $k\ge6$, the ratio of successive values of $k^2 2^{-k}$ is at most $49/72<3/4$. Checking the initial value at six gives
\[
 a_L(t)\le \tfrac83 k^2 2^{-k}\le 9(3/4)^k
 \le 12\exp\big(-g\log(4/3)t/(br)\big).
\]
Hence $\sup_{L\ge2} a_L(t)\le 12e^{-\lambda_{\rm s}t}$ for $t\ge t_{\rm s}$. The scale $r$ enters the rate but is fixed before $L$ and $t$ vary.

\section{Optimal recovery and the replacement channel}\label{sec:recovery}
\subsection{Decoding from the final syndrome}

We now use both sectors. In this section $s$ denotes a joint syndrome unless a sector is specified. Let $P$ range over the sixteen logical Pauli operators modulo phase, with Hermitian representatives. For a fixed syndrome isometry $V_s$ we have $V_sV_s^\dagger=\Pi_s$ and $V_s^\dagger V_u=\delta_{s,u}I_4$. Writing $p_s=\sum_P p_{s,P}$, the channel and the replacement map are
\begin{align*}
 \mathcal N_{L,t}(M)&=\sum_{s,P}p_{s,P}V_s P M P^\dagger V_s^\dagger,\\
 \mathcal R_{L,t}(M)&=\Tr(M)\sum_s p_s\Pi_s/4.
\end{align*}
The latter keeps the physical syndrome marginal, not necessarily its equilibrium value. We use the diamond norm without a factor of $1/2$ and the overlap with the normalized maximally entangled state, not its square root.

\begin{proposition}\label{prop:decoder-identities}
For the full four-dimensional encoding and arbitrary final recovery,
\begin{align}
 \|\mathcal N_{L,t}-\mathcal R_{L,t}\|_\diamond
 &=\sum_{s,P}|p_{s,P}-p_s/16|,\label{eq:exact-diamond}\\
 F_{\rm opt}(L,t)&=\sum_s\max_P p_{s,P}.\label{eq:exact-opt}
\end{align}
\end{proposition}
\begin{proof}
Uniform Pauli averaging replaces $M$ by $\Tr(M)I_4/4$. Thus the triangle inequality for the isometric channels gives the upper bound in~\eqref{eq:exact-diamond}. On the normalized maximally entangled input $|\Phi\rangle$, the vectors $(V_sP\otimes I)|\Phi\rangle$ have pairwise inner products $\delta_{s,u}\Tr(P^\dagger Q)/4$ for labels $(s,P),(u,Q)$. They are orthonormal, so the trace norm on this input attains the bound. This argument does not require minimizing over replacement maps.

For~\eqref{eq:exact-opt}, we give a direct proof of the optimal Pauli recovery rule of Fletcher~\cite[Sec.~2.7, Theorem~1]{Fletcher} to make the optimization over readers explicit. If $K_j$ are the Kraus operators of any recovery, set $D_{js}=K_j V_s$. Then $\sum_j D_{js}^\dagger D_{js}=I_4$. The entanglement fidelity is $\sum_{s,P}p_{s,P}w_s(P)$, where
\[
 w_s(P)=\frac1{16}\sum_j|\Tr(D_{js}P)|^2,\qquad
 \sum_P w_s(P)=\frac14\sum_j\Tr(D_{js}^\dagger D_{js})=1
\]
by Parseval in the orthonormal operator basis $P/2$. This bounds the score by the right-hand side of~\eqref{eq:exact-opt}, without assuming a syndrome measurement. Measuring the syndrome and using $P_s^\dagger V_s^\dagger$ on its block for a maximizing $P_s$ attains equality.
\end{proof}

\begin{proof}[Proof of Theorem~\ref{thm:main}]
Choose the syndrome representatives separately in the two sectors. In sector $i$ write $p_i(u,y)$ for the joint mass of syndrome $u$ and two-bit label $y$, and $p_i(u)$ for its marginal. Write $\widehat p_i(u,\chi)=\sum_y\chi(y)p_i(u,y)$. Fourier inversion gives
\[
 p_i(u,y)-p_i(u)/4=\tfrac14\sum_{\chi\ne1}\chi(y)\widehat p_i(u,\chi).
\]
Consequently $\sum_u\max_y p_i(u,y)\le (1+3a_{i,L}(t))/4$, and the sum of the absolute deviations on the left over $u,y$ is at most $3a_{i,L}(t)$. Independence makes the joint maximum in~\eqref{eq:exact-opt} a product of the sector maxima, even for a joint reader. In~\eqref{eq:exact-diamond}, insert the intermediate product with only the first sector label uniformized and use the triangle inequality. Thus
\begin{align*}
 \tfrac1{16}\le F_{\rm opt}(L,t)&\le \tfrac1{16}\prod_{i=X,Z}(1+3a_{i,L}(t)),\\
 \|\mathcal N_{L,t}-\mathcal R_{L,t}\|_\diamond&\le 3\big(a_{X,L}(t)+a_{Z,L}(t)\big).
\end{align*}
The lower bound follows by replacing the maximum in each row by its average. The signed mass of any joint character factors, with a trivial sector contributing one to its $\ell^1$ norm. Since each sector advantage is at most one, $\Adv_L(t)=\max_i a_{i,L}(t)$ for the maximum over nontrivial four-bit characters.

The two applications of Lemma~\ref{lem:time} can select different times and coarse lengths $r_X,r_Z$. Proposition~\ref{prop:space} propagates the respective uniform components forward, so both spatial estimates are available at every $t\ge2\max\{r_X,r_Z\}$ whenever the corresponding size cutoffs hold. Take $t_0$ to be the larger of the two sector starting times $t_{\rm s}$ and $\lambda$ the smaller of the two rates $\lambda_{\rm s}$. For every $L\ge2$ and $t\ge t_0$ we obtain
\begin{align*}
 \Adv_L(t)&\le12e^{-\lambda t}, &
 \|\mathcal N_{L,t}-\mathcal R_{L,t}\|_\diamond&\le72e^{-\lambda t},\\
 F_{\rm opt}(L,t)&\le\tfrac1{16}(1+36e^{-\lambda t})^2.
\end{align*}
In particular, for $0<\varepsilon<1$, a sufficient time for character advantage at most $\varepsilon$ is $\max\{t_0,\lambda^{-1}\log(12/\varepsilon)\}$. For diamond error at most $\varepsilon$ replace $12$ by $72$. For a fidelity threshold $f>1/16$ it suffices to take $t\ge t_0$ with $36e^{-\lambda t}\le4\sqrt f-1$. The constants are uniform in size and may depend on temperature.
\end{proof}

\subsection{A lower bound from the empty syndrome}\label{sec:precision}

We use the zero chain as the representative of the empty syndrome. Reversibility then makes all three nontrivial Fourier coefficients of this row positive in each sector.

\begin{lemma}\label{lem:return}
For $i\in\{X,Z\}$ put $q_i(L,t)=\exp(-2A_iL^2t)$. For every $L\ge2$ and $t\ge0$,
\begin{align}
 F_{\rm opt}(L,t)&\ge \frac1{16}\prod_{i=X,Z}\bigl(1+3q_i(L,t)\bigr),
 \label{eq:fid-lower}\\
 \|\mathcal N_{L,t}-\mathcal R_{L,t}\|_\diamond
 &\ge \frac32\max_{i=X,Z}q_i(L,t).
 \label{eq:diamond-lower}
\end{align}
\end{lemma}
\begin{proof}
Fix sector $i$. On the event $S_t=0$, the raw cut parities agree with the winding label. For any nontrivial character $\chi$ and $h=\mathbf 1_{\{0\}}/\sqrt{\mu(0)}$, the signed evolution of Section~\ref{sec:spectral} gives
\begin{align*}
 \widehat p_i(0,\chi)
 &=\E_{0,0}\!\left[\chi(Y_t)\mathbf 1_{\{S_t=0\}}\right]
   =\langle h,e^{tQ_\chi}h\rangle_\mu\\
 &\ge \exp\!\left(t\langle h,Q_\chi h\rangle_\mu\right)
   =e^{-2A_iL^2t}.
\end{align*}
The inequality is Jensen's inequality for the spectral measure of the self-adjoint operator $Q_\chi$ at the unit vector $h$. The last equality uses the diagonal entry at $0$. Each of the $2L^2$ bonds leaves the empty syndrome at rate $A_i$.

Fourier inversion at label $0$ adds all three coefficients with positive signs. Thus
\[
 p_i(0,0)-\frac{p_i(0)}4
 =\frac14\sum_{\chi\ne1}\widehat p_i(0,\chi)
 \ge \frac34 q_i(L,t).
\]
For each $u\ne0$, the largest of the four masses $p_i(u,y)$ is at least $p_i(u)/4$. Hence
$\sum_u\max_y p_i(u,y)\ge (1+3q_i(L,t))/4$.
Independence of the two sectors and~\eqref{eq:exact-opt} give~\eqref{eq:fid-lower}.

For the diamond bound, sum the signed differences in~\eqref{eq:exact-diamond} over the other sector and retain the empty-syndrome row in sector $i$. Marginalization contracts the $\ell^1$ norm by the triangle inequality. Put $d_y=p_i(0,y)-p_i(0)/4$. The preceding Fourier estimate gives $d_0\ge3q_i(L,t)/4$. Since $\sum_y d_y=0$, the negative entries have the same total magnitude as the positive entries. Hence
\[
 \|\mathcal N_{L,t}-\mathcal R_{L,t}\|_\diamond
 \ge \sum_y |d_y|
 =2\sum_{y:\,d_y>0}d_y
 \ge 2d_0\ge \tfrac32 q_i(L,t).
\]
Taking the larger of the two sector bounds proves~\eqref{eq:diamond-lower}.
\end{proof}

\begin{remark}[Exact cancellation on the smallest torus]\label{rem:parallel}
At $L=2$ take $\chi(y)=(-1)^{y_1+y_2}$. Each pair of parallel bonds has equal rates and opposite signs because exactly one bond crosses the corresponding cut. Their off-diagonal terms cancel in $Q_\chi$. Starting from the empty syndrome, the signed mass remains supported there. Hence $\widehat p_i(0,\chi)=a_\chi=e^{-8A_i t}$ exactly.
\end{remark}

\begin{proof}[Proof of Corollary~\ref{cor:accuracy}]
At any fixed integer $m\ge2$, the sector with $A_i=A_*$ in~\eqref{eq:fid-lower} gives
\[
 F_{\rm opt}(m,t)-\tfrac1{16}\ge \tfrac3{16}e^{-2A_*m^2t}.
\]
Thus the fidelity cannot reach $1/16+\varepsilon$ before time
$(2A_*m^2)^{-1}\log(3/(16\varepsilon))$. Taking $m=2$ yields the lower bound in~\eqref{eq:lifetime-both}. The upper bound follows from Theorem~\ref{thm:main} with $f=1/16+\varepsilon$. Since $\sqrt{1+16\varepsilon}-1\sim 8\varepsilon$ as $\varepsilon\downarrow0$, both bounds grow logarithmically in $1/\varepsilon$. This order persists for $\sup_{L\ge m}\tau_{1/16+\varepsilon}(L)$ since the lower bound at $m$ still applies.
\end{proof}

\begin{proof}[Proof of Corollary~\ref{cor:diamond}]
The comparison channel changes with time, so we first prove that $\Delta_L(t)$ is nonincreasing. Write $\mathcal D_4(M)=\Tr(M)I_4/4$. The channel representation in Proposition~\ref{prop:decoder-identities} gives
$\mathcal R_{L,t}=\mathcal N_{L,t}\circ\mathcal D_4$.
For $u\ge0$ the semigroup property therefore gives
\[
 \mathcal N_{L,t+u}-\mathcal R_{L,t+u}
 =e^{u\mathcal L}\circ(\mathcal N_{L,t}-\mathcal R_{L,t}).
\]
Postcomposition by a channel contracts the diamond norm. This proves monotonicity. For finite $L$, semigroup continuity also gives continuity of $\Delta_L$. Theorem~\ref{thm:main} gives a common finite time by which each error is at most $\varepsilon$. Consequently
\[
 \{t\ge0:\sup_{L\ge2}\Delta_L(t)\le\varepsilon\}
 =\bigcap_{L\ge2}[\tau^\diamond_\varepsilon(L),\infty)
 =[\sup_{L\ge2}\tau^\diamond_\varepsilon(L),\infty).
\]
This proves the claimed equality without assuming continuity of the supremum over sizes.

By~\eqref{eq:diamond-lower}, at $L=2$ the error is at least $\tfrac32 e^{-8A_*t}$. Reaching error $\varepsilon$ thus requires
$t\ge(8A_*)^{-1}\log(3/(2\varepsilon))$.
Conversely, Theorem~\ref{thm:main} gives $\Delta_L(t)\le\varepsilon$ for every $L$ once $t\ge t_0$ and $72e^{-\lambda t}\le\varepsilon$. The two bounds have the same logarithmic order at fixed rates. For sizes $L\ge m$ with fixed $m\ge2$, the same argument at $L=m$ replaces $8A_*$ in the lower bound by $2A_*m^2$.
\end{proof}

\section{Discussion}
The two bounds used in the proof reflect different obstacles to decoding. At large $L$ the argument constructs a positive part of the error law whose homology is exactly uniform at each syndrome. The residual mass is small on average but can still dominate at a rare syndrome. At smaller $L$ the signed evolution controls the bias directly, without identifying a uniform part. This distinction is why the conclusion is about the best reader's average performance rather than every posterior separately.

\paragraph{Dependence on accuracy.}
Corollaries~\ref{cor:accuracy} and~\ref{cor:diamond} give matching logarithmic orders for two different operational criteria. The fidelity threshold concerns the best possible quantum recovery of the two logical qubits. The diamond error controls all inputs, including those entangled with a reference, for the specified syndrome-preserving replacement channel. In both cases the lower bound comes from the signed return probabilities in a single sector. Its exponent grows with the area, so it weakens with increasing $L$. The matching orders concern the supremum over sizes at fixed rates. The optimal exponential decay constants remain open.

\paragraph{The role of the spectral estimate.}
Even without the signed spectral bound, Proposition~\ref{prop:space} gives a finite uniform lifetime at each fixed accuracy. To see this, choose a side cutoff above which the spatial remainder is below that accuracy. In a time window of length $1/\Gamma$ each bond rings exactly once with probability $\exp(-1)$, independently. At any attempt the flip-or-hold law contains a fair decision with weight $2\theta$. Thus with probability $(2\theta/\exp(1))^{2L^2}$, independently of the initial configuration, one such window adds a uniform binary vector. Homology is then uniform conditional on the syndrome and remains so. Repeating windows handles the finitely many sides below the cutoff. This argument alone does not give the uniform time exponent, since the cutoff depends on the accuracy.

\paragraph{Limitations.}
The proof fixes the rates before choosing the coarse scale. In particular the safety test uses a union bound over assignments of a potentially very large set of auxiliary bits. We obtain neither an estimate of practical storage times nor a sharp low-temperature asymptotic. It would be useful to determine the dependence of $\sup_L\tau_f(L)$ on the pair creation rate and to decide when a comparable argument survives correlated jumps. Equation~\eqref{eq:gen} excludes a bath that coherently couples distinct edges. The result is not a classification of two-dimensional Hamiltonians or a bound on memories using repeated active recovery.

\section*{Use of AI-assisted tools}
AI tools were used for proof exploration, drafting, implementation of the Python checks and review of the arguments.

\end{document}